\documentclass[letterpaper]{raa}

\usepackage{graphicx,times}
\usepackage{natbib}
\usepackage{ragged2e}
\usepackage{amsmath,amssymb}
\usepackage{booktabs}
\usepackage{threeparttable}
\usepackage{float}
\usepackage{subcaption}
\usepackage[pagebackref=true]{hyperref}
\hypersetup{hidelinks}
\bibpunct{(}{)}{;}{a}{}{,}
\providecommand{\nodata}{~$\cdots$~}

\begin{document}

\title{Optical Variability of Five Spider Pulsars Observed with \textit{TESS}}

\volnopage{Vol.0 (20xx) No.0, 000--000}
\setcounter{page}{1}

\author{Yangyang Lin\inst{1,2}
\and Zhen Yan\inst{2,3,4}
\and Xiaowei Wang\inst{2,3}
\and Zhiqiang Shen\inst{2,3,4,5}
\and Hailiang Chen\inst{6}
\and Rongbing Zhao\inst{2,4}
\and Yajun Wu\inst{2,4}
\and Kuo Liu\inst{2,3,4}
\and Liang Chen\inst{2,3}
\and Guohong Yang\inst{1}
\and Rui Wang\inst{7}
\and Fan~Yang\inst{2,5}
\and Chu-Yuan Zhang\inst{2,3}
\and Zhenlong Liao\inst{2,3}
\and Zhipeng Huang\inst{8,9}}

\institute{College of Sciences, Shanghai University, Shanghai 200444, China\\
\and Shanghai Astronomical Observatory, Chinese Academy of Sciences, 80 Nandan Road, Shanghai~200030,~China\\
\and School of Astronomy and Space Sciences, University of Chinese Academy of Sciences, No.~19A~Yuquan~Road, Beijing 100049, China\\
\and State Key Laboratory of Radio Astronomy and Technology, Shanghai Astronomical Observatory, CAS, Shanghai~200030,~China\\
\and School of Physical Science and Technology, ShanghaiTech University, Shanghai 201210, China\\
\and Yunnan Observatories, Chinese Academy of Sciences, Kunming 650216, China\\
\and School of Information Engineering, Sanming University, Sanming 365004, China\\
\and School of Optoelectronic Information Engineering, Hubei University of Education, Wuhan~430205,~China\\
\and Institute of Astronomy and High Energy Physics, Hubei University of Education, Wuhan~430205,~China\\
{\small {\it Correspondence to}: Zhen Yan, \texttt{yanzhen@shao.ac.cn}}\\
\vs\no
{\small Received; accepted}}

\abstract{
Spider millisecond pulsars (MSPs) provide valuable laboratories for studying orbital variability and binary interactions with their low-mass companions. We analyze multi-epoch \textit{Transiting Exoplanet Survey Satellite} (\textit{TESS}) photometry of five spider MSP binaries: the transitional MSPs J1023$+$0038 and J1227$-$4853, the huntsman MSP J1417$-$4402, and the redbacks J2039$-$5617 and J2339$-$0533. Using periodograms, phase-folded light curves, and harmonic modeling, we distinguish true orbital periods from harmonic-dominated photometric signals and examine long-term changes in orbital morphology. J1023$+$0038, J1227$-$4853, and J2339$-$0533 are dominated by the orbital-frequency component, whereas J1417$-$4402 and J2039$-$5617 show dominant second-harmonic signals, with their strongest periodogram peaks occurring near $P_{\mathrm{orb}}/2$. The period recovered for J1023$+$0038 agrees with the independent timing value, while we derive \textit{TESS}-based orbital-period measurements for the other four systems. Multi-epoch light curves reveal changes in the orbital waveform of J2039$-$5617 and J1417$-$4402, including reversals in the relative heights of their orbital maxima. For J1417$-$4402, spectral energy distribution (SED)-constrained \texttt{PHOEBE} modeling of the light curves in Sectors~38 and 65 yields $i=65.93^{+0.20}_{-0.21}{}^\circ$ and $f_{\mathrm{fill}}\simeq0.98$. The same static binary configuration does not reproduce the Sector~102 light curve, and a cool-spot model accounts for its principal asymmetry. These results show that multi-epoch \textit{TESS} photometry can both identify harmonic-dominated orbital signals and trace evolving surface-brightness structures on spider-pulsar companions.
}

\authorrunning{Y. Y. Lin \& Z. Yan}
\titlerunning{Optical Variability of Five Spider Pulsars}
\maketitle

\section{Introduction} \label{sec:intro}
Millisecond pulsars (MSPs) are old, rapidly rotating neutron stars with spin periods typically below $30$~ms and small spin-period derivatives, $\dot{P}\lesssim10^{-19}~\mathrm{s\,s^{-1}}$. Their inferred dipolar magnetic fields, usually $B\sim10^{8}$--$10^{9}$~G, are much weaker than those of ordinary pulsars \citep{lor08}. MSPs are generally thought to be spun up through accretion from binary companions \citep{acrs82}, although the evolutionary pathways leading to the observed MSP population remain incompletely understood.

In the standard recycling picture, MSPs evolve from accreting X-ray binaries. Spider MSPs are compact binaries in which a rotation-powered neutron star orbits a low-mass companion that is strongly irradiated and may be ablated by the pulsar wind \citep{rob13,chen21}. These systems provide a useful probe of the evolutionary pathways of compact MSP binaries \citep{rob13,plj23}. Spider binaries are commonly divided by companion mass into black widows ($M_{\mathrm{c}}\lesssim0.1\,M_\odot$) and redbacks ($0.1\,M_\odot\lesssim M_{\mathrm{c}}\lesssim0.4\,M_\odot$). Most have orbital periods of about 0.1--1.0~days \citep{rob13}, although longer-period systems with redback-like properties are sometimes classified as redback candidates \citep{dhb19}.

Huntsman MSPs form a related class with evolved subgiant or giant companions in wider, several-day orbits than typical redbacks \citep{sss18}. PSR~J1417$-$4402 is a representative example of this class.

Some redbacks switch between accretion-powered and rotation-powered states and are known as transitional MSPs (tMSPs; \citealt{pd22}). Direct evidence for such a transition came in 2013 with the detection of accretion-powered X-ray pulsations from PSR~J1824$-$2452I, which had previously been observed as a rotation-powered radio pulsar \citep{pfb13}. Radio pulsations returned only a few days after its month-long X-ray outburst ended.

Redbacks are particularly useful for optical studies because their nondegenerate companions are often both irradiated and tidally distorted. Their light curves can contain contributions from pulsar heating, ellipsoidal modulation, gravity darkening, and other surface-brightness effects. The relative contribution of each depends on the pulsar spin-down luminosity, the properties of the companion, and the orbital separation \citep{tlm23}. Recent work suggests that ellipsoidal modulation, rather than direct irradiation, dominates the optical variability in roughly half of known redbacks \citep{tlm23}.

Radio surveys and long-term timing provide precise spin and orbital parameters for spider pulsars \citep{ran01,mhb13}, while optical observations probe the companion and its response to pulsar irradiation. This makes it possible to constrain the heating pattern, orbital geometry, and other properties that are difficult to determine from radio data alone \citep{rrs11,btp25}. Combining radio and optical observations therefore provides complementary constraints on component masses, orbital geometry, heating, and evolutionary state.

Optical photometry is also useful for identifying new spider systems, especially when combined with X-ray and $\gamma$-ray observations. This approach has supported the classification of 4FGL~J0427.8$-$6704 as a candidate tMSP \citep{kbc20}, revealed luminous optical and X-ray flares from the putative redback 1FGL~J0523.5$-$2529 \citep{hpb22}, and identified 4FGL~J1318.2$+$6754 as a long-period redback candidate \citep{lcw24}. More recently, \citet{lpt26} searched for \textit{TESS} sources with ellipsoidal light curves and X-ray counterparts and identified four spider-pulsar candidates.

Wide-field optical surveys and space missions, including \textit{Kepler} \citep{wdg10}, Gaia \citep{gbv16}, the Zwicky Transient Facility (ZTF; \citealt{bkg19}), and the Transiting Exoplanet Survey Satellite (TESS; \citealt{rwv15}), have greatly expanded optical studies of MSP binaries. \textit{TESS} was designed to search for transiting planets around bright, nearby stars. Its payload consists of four identical wide-field cameras operating over 600--1000~nm. Each camera covers a $24^{\circ}\times24^{\circ}$ field of view, giving a combined field of $24^{\circ}\times96^{\circ}$. \textit{TESS} follows a 13.7-day elliptical orbit around Earth and typically observes each sector for about 27.4~days, with an interruption near perigee for data downlink \citep{rwv15}.

The high-cadence photometry provided by \textit{TESS} is well suited to detecting orbital variability in compact binaries \citep{ptl20}. In spider systems, modeling the phase-dependent modulation produced by pulsar heating and tidal distortion can constrain the irradiation geometry and orbital inclination \citep{lcw24}. These inferences are not always straightforward, however, because asymmetric heating and limitations in the adopted heating models can bias inclination estimates derived from optical light curves \citep{ckb23}.

In this work, we analyze \textit{TESS} observations of five spider MSPs. Section~\ref{sec:MSP} describes the sample and photometry. Section~\ref{sec:periodicity} presents the periodicity analysis, Section~\ref{sec:orbital_variability} examines the harmonic structure and long-term variability, Section~\ref{sec:photometric_modeling} presents the photometric modeling of PSR~J1417$-$4402, and Section~\ref{sec:conclusion} summarizes the main results.

\section{Sample and \textit{TESS} Photometry} \label{sec:MSP}
Sources in the Australia Telescope National Facility (ATNF) Pulsar Catalogue \citep{mht05} were first cross-matched with the \textit{TESS} light-curve products available from the Barbara A.~Mikulski Archive for Space Telescopes (MAST)\footnote{\url{https://archive.stsci.edu/}} using a search radius of $0.2^\circ$. Since this radius is much larger than the \textit{TESS} pixel scale and was used only to identify candidate matches, each source was subsequently checked against its published optical counterpart before the corresponding \textit{TESS} Input Catalog (TIC) identifier was adopted. We then retrieved the 2-min-cadence light curves processed by the Science Processing Operations Center (SPOC) pipeline \citep{swb15,jtm16}. Five spider MSPs with available SPOC target light curves were included in the final sample. PSRs~J1023$+$0038 and J1417$-$4402 have been studied previously with \textit{TESS}. Here, we extend their temporal coverage and analyze all five systems using the same procedure. We retrieved the FITS files via MAST's \textit{TESS} bulk-download scripts\footnote{\url{https://archive.stsci.edu/tess/bulk_downloads/bulk_downloads_ffi-tp-lc-dv.html}}. MAST released the Sector~102 light curve on 2026 May~22. Table~\ref{tab:1} summarizes the observations, basic light-curve properties, and periodogram-fit quantities for the five targets.

For the subsequent analysis, we extracted the Pre-search Data Conditioning Simple Aperture Photometry (\texttt{PDCSAP}) fluxes from the downloaded FITS files. The \texttt{PDCSAP} light curves are derived from the simple-aperture photometry (\texttt{SAP}) fluxes after removal of common instrumental systematics by the SPOC Pre-search Data Conditioning module and application of pipeline corrections for crowding and aperture losses \citep{swb15,jtm16}. Nonfinite measurements were discarded, and only cadences with \texttt{QUALITY}=0 were retained.

We assessed possible contamination from nearby sources using the \texttt{CROWDSAP} keyword in each light-curve FITS file. \texttt{CROWDSAP} gives an estimate of the fraction of the flux within the optimal photometric aperture that comes from the target, with values closer to unity indicating lower contamination from neighboring sources. Since this estimate depends on the adopted aperture and catalog information, the crowding correction applied to the \texttt{PDCSAP} fluxes can reduce contamination-related effects but may not remove them completely. We therefore used the \texttt{CROWDSAP} values only as an indicator of the likely crowding level. The values were read directly from the FITS headers and are listed in Table~\ref{tab:1}.

\textbf{Transitional MSPs.}
PSR~J1023$+$0038 (TIC~277798746) has a G-type companion \citep{ta05}. Since an accretion disk re-formed in 2013, the system has remained in a subluminous disk state. Optical observations during this state show an orbital modulation associated with the irradiated companion and the accretion disk, together with rapid flares and occasional short-lived dips \citep{sln15}. Continuous $K2$ monitoring also revealed a variable, roughly sinusoidal modulation at the orbital period, superposed with flares lasting from minutes to several hours and longer-term changes in the mean optical flux \citep{prc18}. A previous \textit{TESS} study recovered an orbital period of $4.7816\pm0.0015$~hr from Sector~8 \citep{ptl20}. The optical flaring behavior of PSR~J1023$+$0038 has also been studied with high-cadence \textit{Kepler} and \textit{TESS} photometry \citep{zyl24}.

\textit{TESS} observed the system in Sectors~8, 35, 45, 46, 62, 72, and 89 between 2019 and 2025. Short-timescale variability is present in all seven sectors. The light curves show irregular features with rapid rises and declines, whose frequency and amplitude vary from sector to sector. Even with this strong aperiodic variability, a recurrent modulation remains visible throughout the observations. The overall behavior is consistent with the aperiodic variability and flaring activity previously reported at X-ray, ultraviolet, optical, and radio wavelengths \citep{cbc14,bch25}.

PSR~J1227$-$4853 (TIC~21162863) transitioned from a disk-dominated state to a rotation-powered MSP state near the end of 2012. This transition was accompanied by a decrease in optical brightness and the disappearance of optical emission lines associated with the accretion disk \citep{bph14}. Optical spectroscopy indicates a mid-G-type companion whose apparent spectral type changes from about G5 to F5 over the orbit, providing direct evidence for irradiation \citep{mpb15}. Multiband optical light curves obtained in the radio-pulsar state show orbital modulation with a clear asymmetry around the flux maximum, suggesting that simple direct irradiation may not fully account for the observed heating pattern \citep{sbc21}.

\begin{figure}[!t]
\centering
\includegraphics[width=0.9\textwidth]{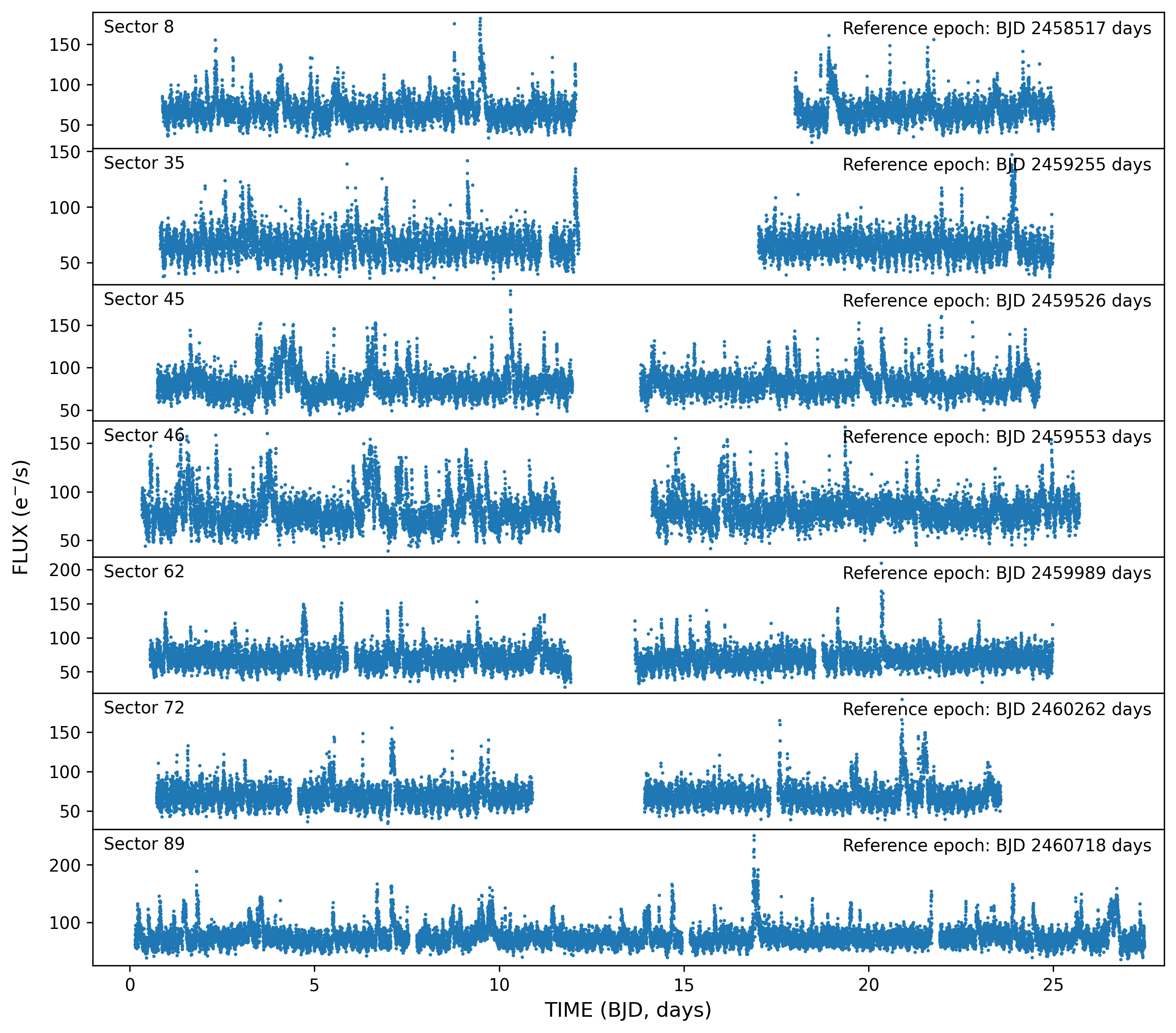}
\par\vspace{1pt}
(a) PSR~J1023$+$0038

\vspace{4pt}

\includegraphics[width=0.9\textwidth]{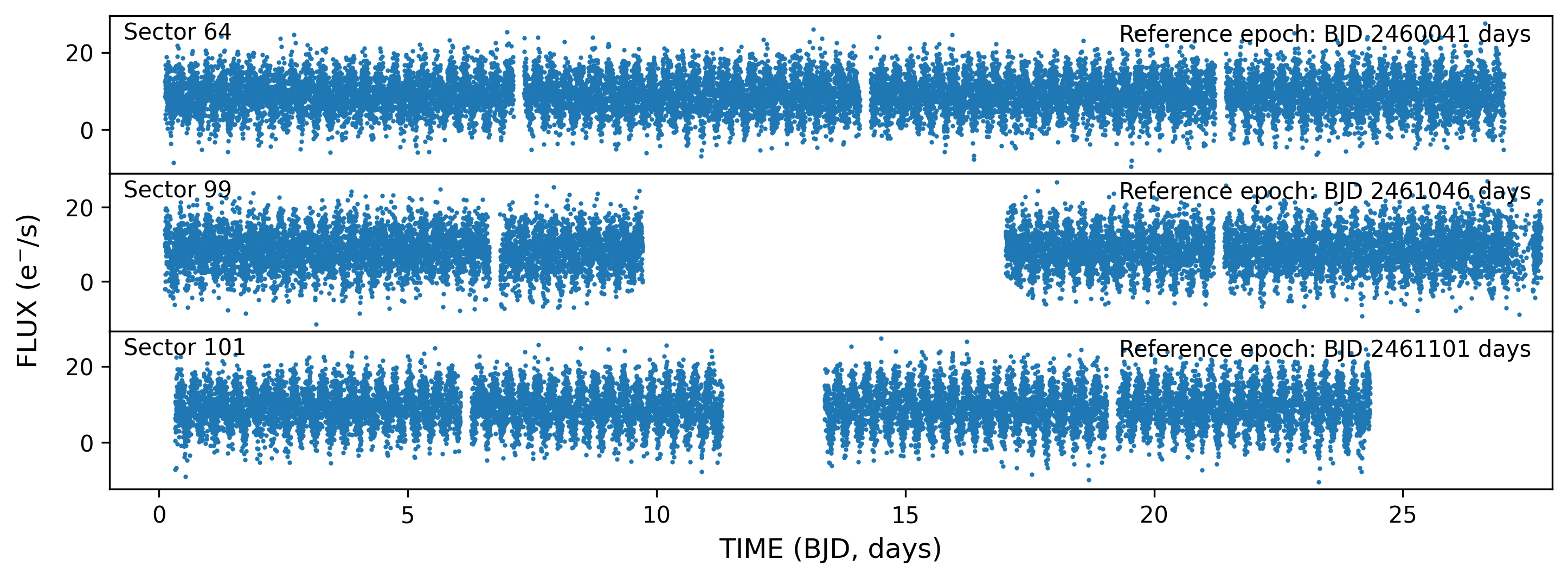}
\par\vspace{1pt}
(b) PSR~J1227$-$4853

\caption{\textit{TESS} light curves of PSR~J1023$+$0038 (upper panel) and PSR~J1227$-$4853 (lower panel). The observing sectors are indicated in each panel, and time is measured in days from the BJD reference epoch annotated in that panel.}
\label{fig:lc1}
\end{figure}

Across the three observed sectors, PSR~J1227$-$4853 shows relatively low \texttt{PDCSAP} fluxes, with some measurements falling below zero (lower panel of Figure~\ref{fig:lc1}). Even so, recurrent orbital modulation is visible in Sectors~64, 99, and 101. The overall variability pattern is similar in all three sectors, although the light curves contain several short interruptions and a longer gap in Sector~99.

\textbf{Huntsman MSP.}
PSR~J1417$-$4402 (TIC~242477126) is a huntsman MSP, a long-period spider system with an evolved companion in a $\sim5.4$-day orbit \citep{swi17, sss18}. Ground-based optical photometry shows a double-peaked light curve dominated by ellipsoidal modulation from the tidally distorted companion, with little evidence for strong direct irradiation \citep{scc15,crr16}. Complex and persistent H$\alpha$ emission was initially interpreted as possible evidence for an accretion disk, but later optical spectroscopy showed that it can instead be explained by a magnetically driven wind from the evolved companion interacting with the pulsar wind \citep{sss18}. A previous analysis of the \textit{TESS} data available at the time found no significant periodogram peak and was unable to recover the orbital period from the \textit{TESS} observations alone \citep{ptl20}.

\begin{figure}[htbp]
    \centering

    \includegraphics[width=0.9\textwidth]{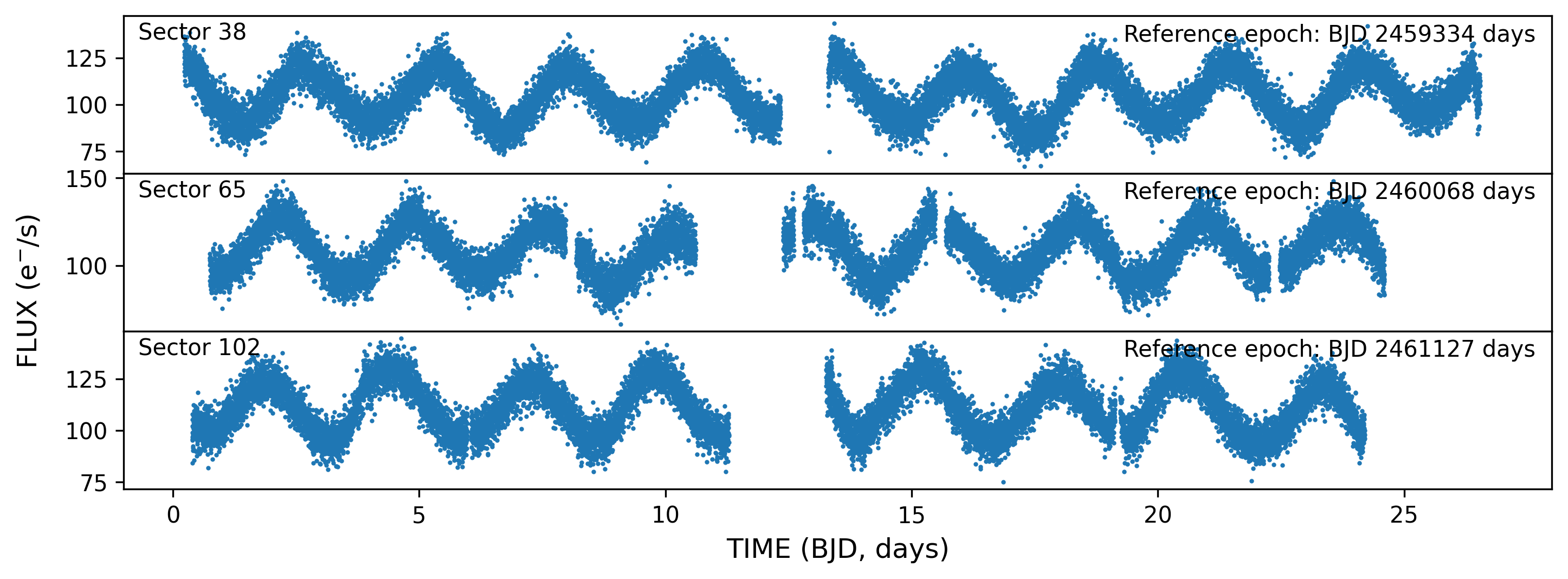}
    \par\vspace{1pt}

    \caption{\textit{TESS} light curve of PSR~J1417$-$4402 obtained from Sectors~38, 65, and 102.}
    \label{fig:lc2}
\end{figure}

\textit{TESS} observed PSR~J1417$-$4402 in Sectors~38, 65, and 102 over a span of about five years. It is the brightest source in our sample and shows smooth, regular modulation (Figure~\ref{fig:lc2}). The modulation is clearly visible over successive cycles in all three sectors, although both its shape and amplitude change between sectors.

\textbf{Redback MSPs.}
PSR~J2039$-$5617 (TIC~1989307811) shows a double-peaked optical light curve characteristic of ellipsoidal distortion, but the unequal heights and colors of the two maxima point to an asymmetric surface-temperature distribution on the companion \citep{smd15}. Optical spectroscopy suggests a mid-G-type companion with modest temperature changes over the orbit, while light curves obtained at different epochs show substantial variations in shape and in the relative heights of the two peaks \citep{ssh19,cnv20}. Optical observations have established an orbital period of about $0.228$~d, although modeling remains complicated by asymmetric heating and long-term changes in the optical light curve \citep{cnv20}. \textit{TESS} observed the source in Sectors~67, 94, and 101 between 2023 July~1 and 2026 March~27.

PSR~J2339$-$0533 (TIC~2052434280) is another redback, with a strongly irradiated, nondegenerate companion in a $\sim4.6$-hr orbit. Its optical light curve shows large-amplitude orbital modulation as the heated hemisphere of the companion rotates in and out of view. Early multiband observations inferred a strong temperature contrast across the companion, with the heated side reaching approximately 6900~K and the unilluminated side remaining below about 3000~K \citep{rrs11}. Later photometric and spectroscopic modeling showed that the asymmetric light curves require additional hot regions, possibly associated with magnetic poles on the companion, and suggested that their locations changed over an eight-year observing baseline \citep{krf20}. \textit{TESS} observed this system in Sectors~70 and 92 between 2023 September and 2025 June.

\begin{figure}[htbp]
\centering

\includegraphics[width=0.9\textwidth]{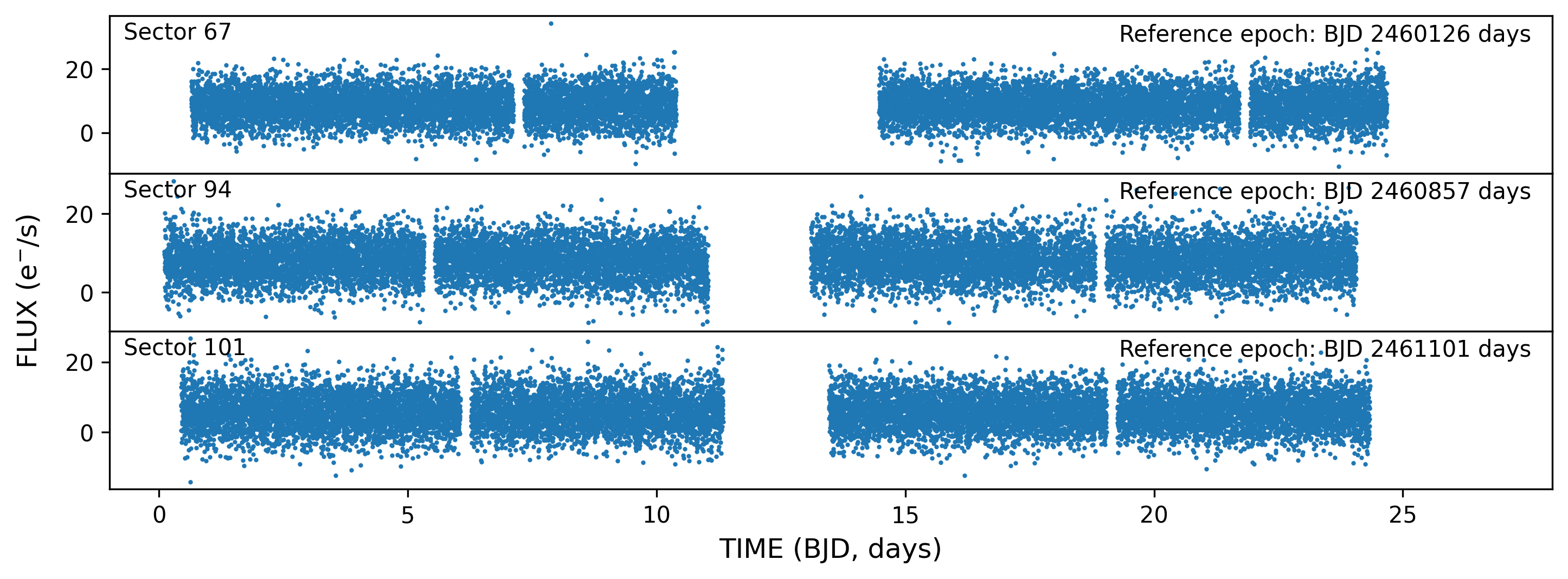}
\par\vspace{1pt}
(a) PSR~J2039$-$5617

\vspace{4pt}

\includegraphics[width=0.9\textwidth]{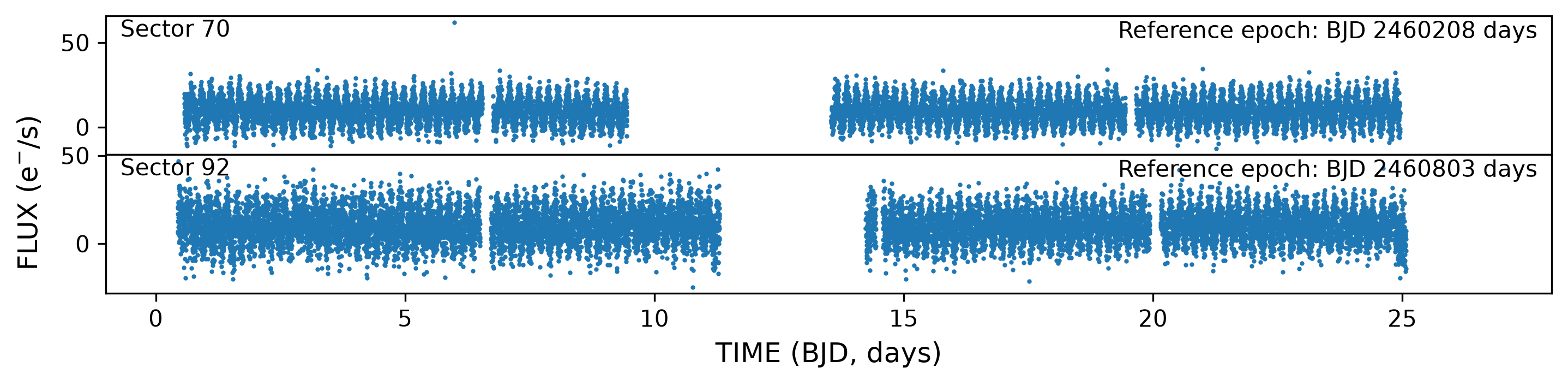}
\par\vspace{1pt}
(b) PSR~J2339$-$0533

\caption{\textit{TESS} light curves of PSR~J2039$-$5617 (upper panel) and PSR~J2339$-$0533 (lower panel).}
\label{fig:lc3}
\end{figure}

Both PSR~J2039$-$5617 and PSR~J2339$-$0533 have relatively low \textit{TESS} flux levels and show substantial scatter. Even so, recurrent variability is still visible in the observed sectors, as shown in Figure~\ref{fig:lc3}.

\begin{table*}[!htbp]
\centering
\scriptsize
\setlength{\tabcolsep}{2.5pt}
\renewcommand{\arraystretch}{1.08}
\caption{\textit{TESS} Observations and Photometric/Periodogram Properties of the Five MSP Binaries.}
\label{tab:1}
\resizebox{\textwidth}{!}{%
\begin{tabular}{lcccccc}
\hline\hline
\multicolumn{1}{c}{Source} & $T_{\mathrm{start}}/T_{\mathrm{end}}$ & Sector/Cam./CCD & $T_{\mathrm{mag}}$ & Coverage & CROWDSAP & PCR \\
\multicolumn{1}{c}{(PSR)} & \multicolumn{1}{c}{(MM-DD hh:mm:ss / MM-DD hh:mm:ss (YYYY))} & & & (\%) & & \\
\midrule
J1023$+$0038 & 02-02 20:48:59 / 02-27 12:07:44 (2019) & 8/1/3  & 15.8571 & 73.28 & 0.66847 & 1005 \\
             & 02-09 22:06:57 / 03-06 11:37:14 (2021) & 35/1/3 &         & 76.06 & 0.79569 &      \\
             & 11-07 00:05:50 / 12-02 02:59:20 (2021) & 45/4/2 &         & 87.62 & 0.81763 &      \\
             & 12-03 01:33:27 / 12-30 04:53:07 (2021) & 46/3/2 &         & 84.13 & 0.60468 &      \\
             & 02-12 22:40:34 / 03-10 15:46:39 (2023) & 62/1/3 &         & 86.43 & 0.80573 &      \\
             & 11-11 16:19:54 / 12-07 01:45:28 (2023) & 72/2/4 &         & 76.27 & 0.72357 &      \\
             & 02-11 15:25:21 / 03-11 09:49:26 (2025) & 89/1/4 &         & 95.92 & 0.70935 &      \\
\midrule
J1227$-$4853 & 04-06 14:48:45 / 05-03 12:50:47 (2023) & 64/2/3  & 18.0214 & 97.26 & 0.20341 & 9900 \\
              & 01-05 14:41:43 / 02-02 06:40:41 (2026) & 99/3/4  &         & 70.67 & 0.15699 &      \\
              & 03-01 04:41:17 / 03-27 07:24:58 (2026) & 101/2/4 &         & 82.41 & 0.16264 &      \\
\midrule
J1417$-$4402 & 04-29 08:52:20 / 05-26 01:02:07 (2021) & 38/1/1  & 15.1055 & 94.77 & 0.28058 & 452 \\
              & 05-04 05:49:58 / 06-01 03:07:27 (2023) & 65/1/1  &         & 76.04 & 0.23817 &     \\
              & 03-27 12:36:44 / 04-21 05:04:15 (2026) & 102/1/2 &         & 87.30 & 0.33610 &     \\
\midrule
J2039$-$5617 & 07-01 03:29:01 / 07-28 21:25:14 (2023) & 67/2/4  & 17.5551 & 69.33 & 0.26152 & 508 \\
              & 06-29 23:57:53 / 07-25 03:14:10 (2025) & 94/2/3  &         & 84.04 & 0.31730 &     \\
              & 03-01 14:36:31 / 03-27 01:04:56 (2026) & 101/4/4 &         & 83.85 & 0.33412 &     \\
\midrule
J2339$-$0533 & 09-20 20:54:43 / 10-16 07:45:37 (2023) & 70/1/1 & 18.6096 & 77.99 & 0.30316 & 11057 \\
              & 05-07 11:12:26 / 06-03 03:19:49 (2025) & 92/4/3 &         & 79.19 & 0.12859 &       \\
\bottomrule
\end{tabular}
}

\par\vspace{1pt}
\noindent
\begin{minipage}{\textwidth}
\footnotesize
\justifying
\setlength{\parindent}{0pt}
\textbf{Notes.} All source names refer to pulsars (PSRs). Sector/Cam./CCD identifies the \textit{TESS} observing sector, camera, and CCD, respectively. $T_{\mathrm{mag}}$ is the catalog \textit{TESS} magnitude. Coverage denotes the fraction of the nominal sector time span represented by retained light-curve cadences. The listed \texttt{CROWDSAP} values are the FITS-header values discussed in Section~\ref{sec:MSP}. PCR corresponds to the dominant full-baseline periodogram feature and is defined in Section~\ref{sec:periodicity}.
\end{minipage}
\end{table*}

\section{Periodicity Analysis}\label{sec:periodicity}
We searched the \textit{TESS} light curves for periodic signals using a weighted generalized Lomb--Scargle periodogram computed over the full observing baseline \citep{lom76, scr82, zk09, van18}. Within each sector, we first removed outliers by iterative $6\sigma$ clipping and normalized the remaining fluxes independently as
\begin{equation}
x_{s,i}=\frac{F_{s,i}}{\widetilde{F}_{s}}-1,
\label{eq:sector_normalization}
\end{equation}
where $\widetilde{F}_{s}$ is the median \texttt{PDCSAP} flux in sector $s$. The photometric uncertainties were scaled by the same median. The normalized light curves were then concatenated in chronological order using their original BTJD values, so that gaps both within and between sectors were preserved.

We computed the periodograms with the \texttt{LombScargle} implementation in \texttt{Astropy} \citep{ast13, ast18, ast22}, using the photometric uncertainties for inverse-variance weighting. A floating-mean, single-term sinusoidal model (\texttt{nterms=1}) was adopted. We searched periods from 1 to 300~hr on a uniform frequency grid with a spacing ten times finer than the nominal Rayleigh resolution, $1/T$, where $T$ is the full observing baseline. The periodograms were calculated with the \texttt{psd} normalization and divided by their median powers.

To account for the frequency-dependent background, we fitted each normalized periodogram $\mathcal{P}(f)$ with a power-law-plus-constant continuum while iteratively excluding prominent periodic features:
\begin{equation}
C(f)=Af^{-\alpha}+C_{0},
\qquad
W(f)=\frac{\mathcal{P}(f)}{C(f)},
\label{eq:noise_continuum}
\end{equation}
where $W(f)$ is the continuum-divided, or whitened, periodogram. We quantified the strength of a selected feature at $f_{\mathrm{peak}}$ using the peak-to-continuum power ratio (PCR),
\[
\mathrm{PCR}=W(f_{\mathrm{peak}})
=\frac{\mathcal{P}(f_{\mathrm{peak}})}{C(f_{\mathrm{peak}})}.
\]
The PCR is used here only as a descriptive measure of peak strength.

Candidate peaks in the final whitened periodograms were selected based on their power, prominence, and separation from nearby spectral features. Closely spaced maxima belonging to the same broad feature or arising from sampling aliases were grouped, with only the strongest representative retained. For each selected peak, we refined the frequency through a dense local search around the candidate maximum and converted the result to a period using $\widehat{P}=1/\widehat{f}$.

We estimated period uncertainties from 1000 block-bootstrap realizations. Each realization preserved the original time stamps and sector boundaries, while blocks of correlated residuals were resampled independently within each sector. The symmetric bootstrap uncertainty was taken as half the central 68\% interval, $(P_{84}-P_{16})/2$.

\begin{figure}[!t]
\centering
\begin{minipage}[t]{\linewidth}
    \centering
    \includegraphics[width=\linewidth]{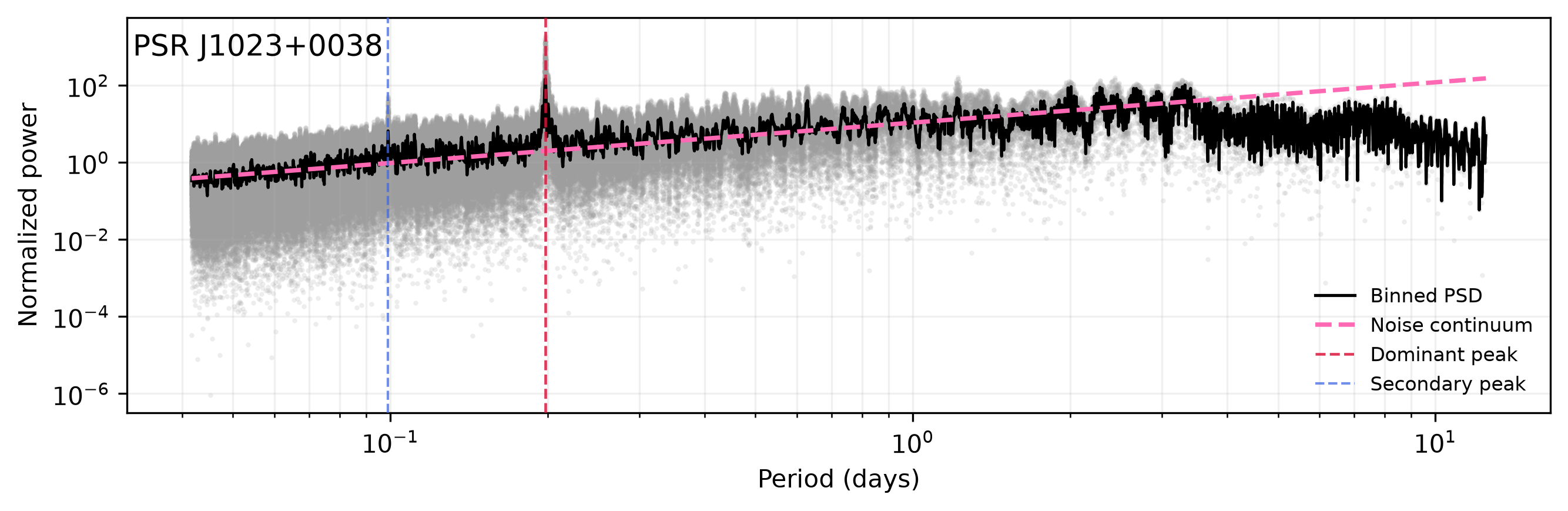}
    \vspace{1pt}
    \textbf{(a)} PSR~J1023$+$0038
\end{minipage}

\vspace{4pt}

\begin{minipage}[t]{\linewidth}
    \centering
    \includegraphics[width=\linewidth]{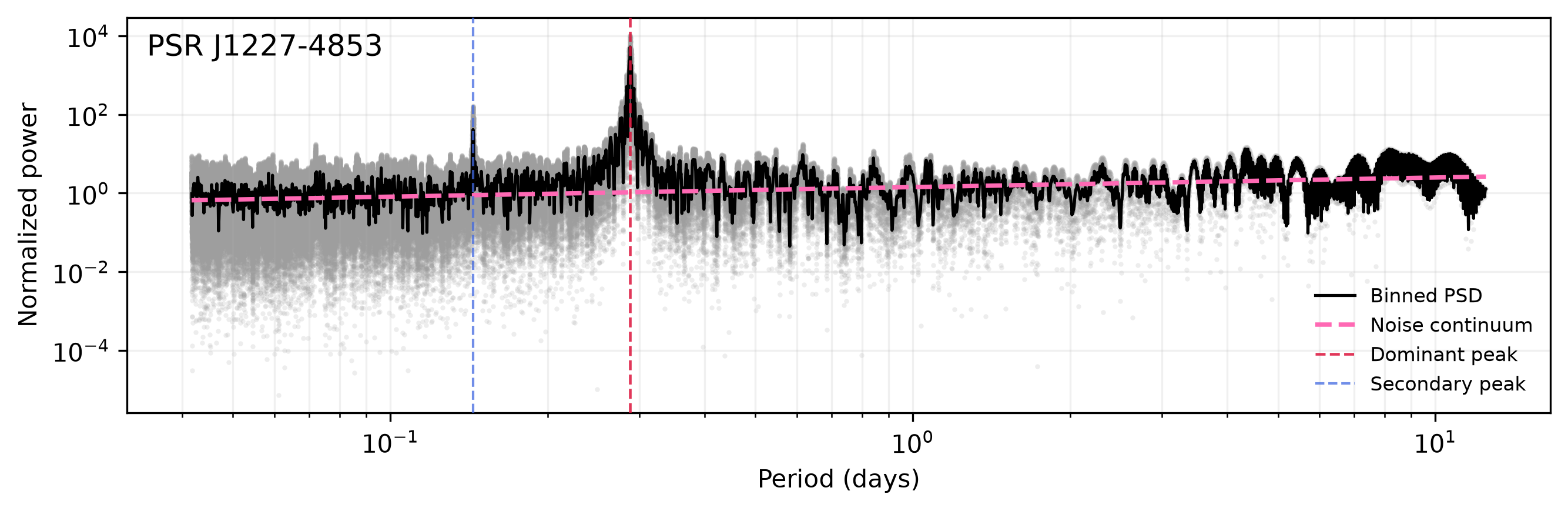}
    \vspace{1pt}
    \textbf{(b)} PSR~J1227$-$4853
\end{minipage}

\vspace{4pt}

\begin{minipage}[t]{\linewidth}
    \centering
    \includegraphics[width=\linewidth]{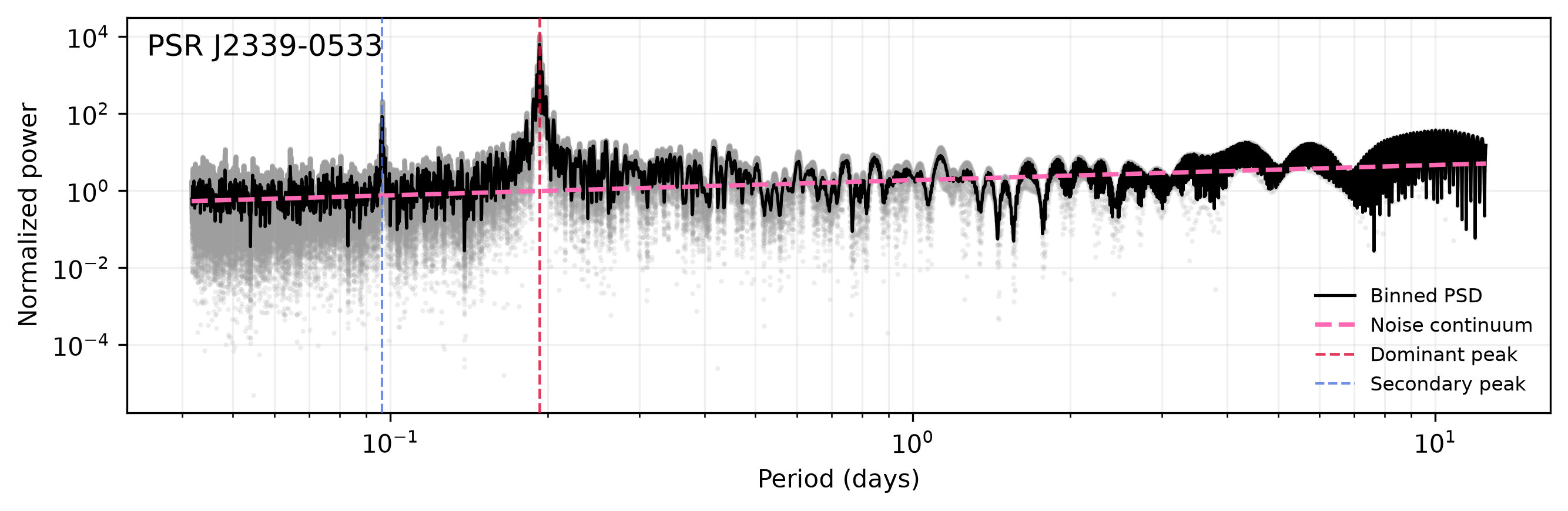}
    \vspace{1pt}
    \textbf{(c)} PSR~J2339$-$0533
\end{minipage}

\caption{Full-baseline PSD of PSRs~J1023$+$0038, J1227$-$4853, and J2339$-$0533, whose strongest periodogram peaks occur at the orbital frequency. The spectra were derived from weighted generalized Lomb--Scargle periodograms computed with \texttt{psd} normalization. In each panel, the gray points show the normalized periodogram, the black curve shows the binned PSD, the magenta dashed curve represents the fitted noise continuum, the red dashed vertical line marks the dominant peak associated with the orbital period, and the blue dashed vertical line marks the selected secondary peak near $2f_{\mathrm{orb}}$, where present.}
\label{fig:psd_orbdom}
\end{figure}

\begin{figure}[!t]
\centering
\begin{minipage}[t]{\linewidth}
    \centering
    \includegraphics[width=\linewidth]{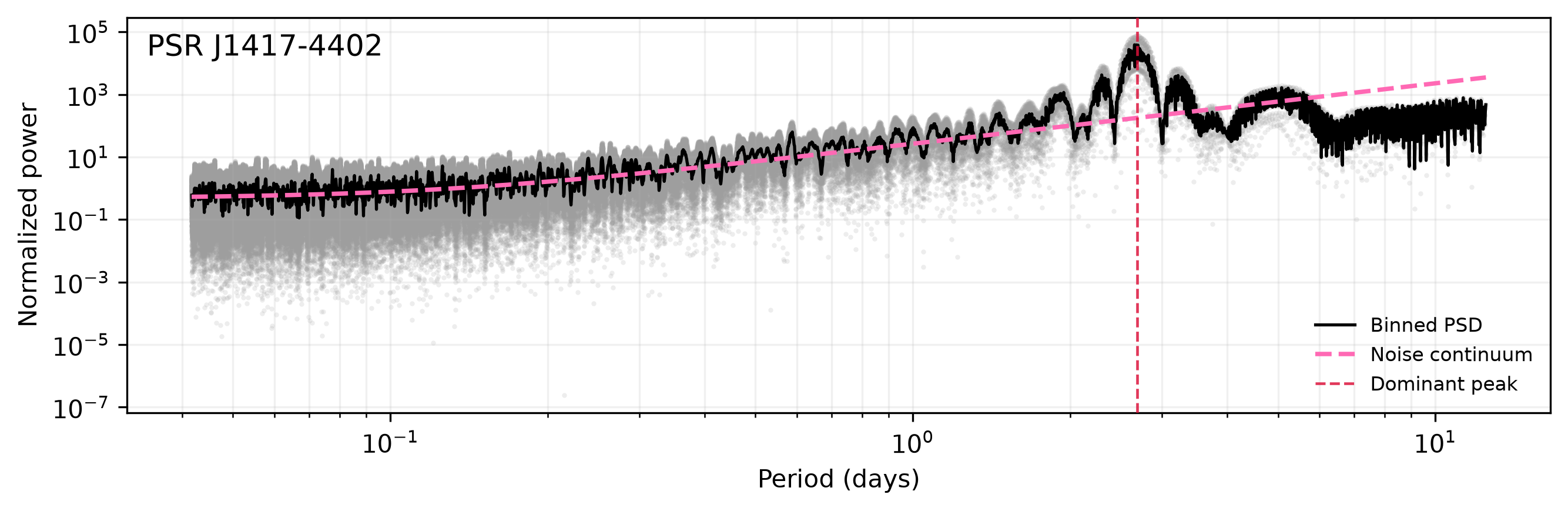}
    \vspace{1pt}
    \textbf{(a)} PSR~J1417$-$4402
\end{minipage}

\vspace{4pt}

\begin{minipage}[t]{\linewidth}
    \centering
    \includegraphics[width=\linewidth]{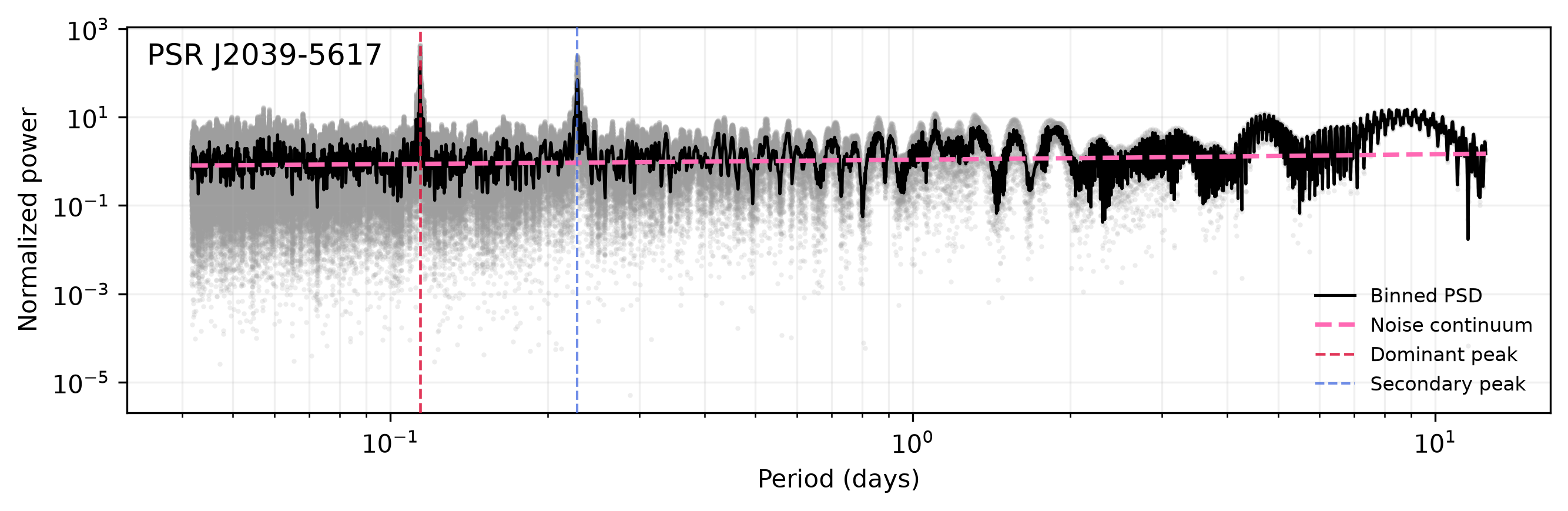}
    \vspace{1pt}
    \textbf{(b)} PSR~J2039$-$5617
\end{minipage}

\caption{Full-baseline PSD of PSRs~J1417$-$4402 and J2039$-$5617, the two systems for which the strongest periodogram peak occurs near $2f_{\mathrm{orb}}$ rather than at $f_{\mathrm{orb}}$. The plotting conventions are the same as in Figure~\ref{fig:psd_orbdom}. Here the red dashed vertical line marks the dominant half-orbital-period feature, while the blue dashed vertical line indicates the weaker feature at or near the orbital frequency where selected.}
\label{fig:psd_halfdom}
\end{figure}

The full-baseline power spectral densities (PSDs), derived from the Lomb--Scargle periodograms with \texttt{psd} normalization, are shown in Figures~\ref{fig:psd_orbdom} and \ref{fig:psd_halfdom}. Figure~\ref{fig:psd_orbdom} contains the three systems whose dominant peak lies at the orbital frequency, while Figure~\ref{fig:psd_halfdom} contains the two systems whose strongest peak lies near $2f_{\mathrm{orb}}$, or equivalently near $P_{\mathrm{orb}}/2$.

Residual aperiodic variability remains in PSR~J1023$+$0038 even after the most extreme outliers are removed, but its full-baseline periodogram still shows a clear feature at the orbital frequency (Figure~\ref{fig:psd_orbdom}(a)). The dominant peak corresponds to $P_{\mathrm{orb}}=0.198097\pm0.000015$~days (Table~\ref{tab:2}), with a PCR of approximately 1005 (Table~\ref{tab:1}). This period agrees with the established orbital value and with previous timing and optical measurements \citep{ta05,akh13}.

Clear orbital features are also present in the periodograms of PSRs~J1227$-$4853 and J2339$-$0533 (Figure~\ref{fig:psd_orbdom}(b) and (c)). Their dominant peaks give orbital periods of $0.287889\pm0.000050$ and $0.193099\pm0.000006$~days, with PCRs of approximately 9900 and 11057, respectively. Both systems also show weaker peaks at $0.143963\pm0.000038$ and $0.096549\pm0.000031$~days. These frequencies lie close to $2f_{\mathrm{orb}}$, identifying them as the second harmonics of the orbital modulation. The corresponding PCRs are approximately 186 and 284.

\section{Orbital Variability and Harmonic Modulation} \label{sec:orbital_variability}
\subsection{Identification of the Orbital Periods}
The full-baseline periodograms show two main patterns. For PSRs~J1023$+$0038, J1227$-$4853, and J2339$-$0533, the strongest peak lies at the orbital frequency and is therefore associated with $P_{\mathrm{orb}}$. In all three systems, this component remains detectable despite transient flares, photometric scatter, and additional harmonic structure.

For PSR~J1023$+$0038, the photometric period agrees with the precise radio-timing value of $0.1980963569(3)$~days \citep{akh13}. Its formal uncertainty is also smaller than that of the earlier single-sector \textit{TESS} measurement reported by \citet{ptl20}.

We also used the multi-epoch \textit{TESS} observations to examine whether they could constrain the orbital-period derivative, $\dot{P}_{\mathrm{orb}}$. The resulting precision, however, is much poorer than that available from pulsar timing, so we do not report a $\dot{P}_{\mathrm{orb}}$ measurement here.

PSRs~J1417$-$4402 and J2039$-$5617 show a different periodogram structure (Figure~\ref{fig:psd_halfdom}(a) and (b)). For PSR~J1417$-$4402, the strongest feature lies near half the orbital period determined from radial-velocity measurements, while the signal at the orbital frequency is much weaker. With the longer multi-sector baseline used here, the second-harmonic modulation is clearly recovered, unlike in the earlier and more limited \textit{TESS} data set \citep{ptl20}. PSR~J2039$-$5617 also shows features near both $P_{\mathrm{orb}}$ and $P_{\mathrm{orb}}/2$, with the half-period feature being stronger.

A dominant periodogram peak at $P_{\mathrm{orb}}/2$ is therefore expected when the optical modulation is strongly double peaked. For these systems, we identify $P_{\mathrm{orb}}$ by considering the periodogram together with the folded light-curve morphology and independently measured orbital ephemerides. The relative strengths of the orbital-frequency and second-harmonic components further provide a useful framework for interpreting the observed orbital modulation. The physical origins of the different light-curve morphologies and their implications for the five systems are discussed in Section~\ref{sec:two}.

\subsection{Harmonic Interpretation of the Orbital Modulation}\label{sec:two}
The orbital-frequency and second-harmonic components provide complementary information about the physical processes shaping the optical light curves. The orbital-frequency component can trace the brightness contrast between the two orbital conjunctions, primarily reflecting irradiation and other asymmetric surface-brightness structures. The second harmonic is mainly associated with ellipsoidal modulation caused by tidal deformation of the companion, which produces two maxima and two minima per orbital cycle \citep{mn93,kcv18}. To characterize the relative contributions of these components, we adopted a phenomenological model with two phase-locked sinusoidal terms:
\begin{equation}
f(t)=A_0+A_1\cos\left[\frac{2\pi(t-t_0)}{P_{\mathrm{orb}}}\right]-A_2\cos\left[\frac{4\pi(t-t_0)}{P_{\mathrm{orb}}}\right].
\label{eq:sim}
\end{equation}
Here, $A_0$ sets the constant flux level for a given fit. The coefficient $A_1$ is the signed, phase-locked amplitude of the orbital-frequency term, while $A_2$ is the nonnegative amplitude of the second harmonic. The orbital-frequency component traces the brightness difference between the two conjunctions and can include contributions from irradiation, starspots, asymmetric heat redistribution, or other large-scale surface-brightness structures. The second-harmonic component is mainly associated with ellipsoidal deformation. We define $t_0$ as the epoch of the companion's superior conjunction and use the minus sign before $A_2$ so that the second-harmonic term alone produces minima at orbital phases $\phi=0$ and $0.5$, with maxima at $\phi=0.25$ and $0.75$.

We use Equation~\ref{eq:sim} to identify the orbital period and describe the asymmetry between the two conjunctions. The detailed relations are given in Appendix~\ref{app:harmonic_model}. Independent orbital ephemerides are used to resolve the half-cycle ambiguity that arises when the second harmonic dominates the light curve.

For PSR~J1417$-$4402, we jointly fitted the Sector~38 and 65 light curves using the radial-velocity ephemeris of \citet{scc15}. The phase-folded profile remains clearly double peaked, with the flux near superior conjunction slightly lower than that near inferior conjunction. We obtain $A_1=-1.291^{+0.047}_{-0.049}~\mathrm{e^-\,s^{-1}}$ and $A_2=15.857^{+0.051}_{-0.049}~\mathrm{e^-\,s^{-1}}$. The much larger $A_2$ shows that the fitted waveform is dominated by the second harmonic, which explains the strongest periodogram peak near $P_{\mathrm{orb}}/2$. The negative $A_1$ indicates that the source is slightly fainter at superior conjunction than at inferior conjunction. The fit gives $P_{\mathrm{orb}}=5.373721^{+0.000046}_{-0.000048}$~days and $t_0=2459335.332421^{+0.009919}_{-0.009918}\,\mathrm{BJD}_{\mathrm{TDB}}$. The fitted period agrees with the orbital period reported by \citet{crr16}.

PSR~J2039$-$5617 also shows a double-peaked orbital waveform, but the two fitted components are closer in amplitude. We obtain $A_1=+0.568^{+0.064}_{-0.076}~\mathrm{e^-\,s^{-1}}$ and $A_2=0.831^{+0.065}_{-0.076}~\mathrm{e^-\,s^{-1}}$. The larger value of $A_2$ again accounts for the stronger periodogram peak near $P_{\mathrm{orb}}/2$ than at the orbital frequency. The positive $A_1$ indicates that the source is brighter at superior conjunction than at inferior conjunction, as seen in Figure~\ref{fig:sector_folded_lc}(d). The fitted orbital period is $P_{\mathrm{orb}}=0.2279820^{+0.0000028}_{-0.0000026}$~days, with a superior-conjunction epoch of $t_0=2460126.590623^{+0.008318}_{-0.008454}~\mathrm{BJD}_{\mathrm{TDB}}$.

The five systems exhibit distinct orbital light-curve morphologies, reflecting the relative contributions of pulsar-induced heating and ellipsoidal modulation. PSRs J1023$+$0038, J1227$-$4853, and J2339$-$0533 show predominantly single-peaked profiles, mainly associated with the changing visibility of the irradiated hemispheres. Previous studies have also identified asymmetric heating in J1227$-$4853 and localized hot regions in J2339$-$0533 \citep{sbc21,krf20}. By comparison, PSRs J1417$-$4402 and J2039$-$5617 exhibit double-peaked profiles dominated by ellipsoidal modulation, particularly J1417$-$4402, whose companion nearly fills its Roche lobe \citep{scc15,crr16,sss18}.

Harmonic analysis further quantifies these differences. The orbital-frequency component dominates the modulation in the three single-peaked systems, whereas the second harmonic is particularly prominent in J1417$-$4402. PSR J2039$-$5617 exhibits comparable contributions from both components, together with unequal maxima indicative of an asymmetric surface-brightness distribution \citep{smd15,ssh19,cnv20}. These results establish a consistent connection between the observed light-curve morphologies and the underlying orbital modulation mechanisms.

\subsection{Long-term Evolution of the Orbital Modulation}
\label{sec:longterm}

\begin{figure*}[htbp]
\centering

\begin{minipage}[t]{0.32\textwidth}
    \centering
    \includegraphics[width=\linewidth]{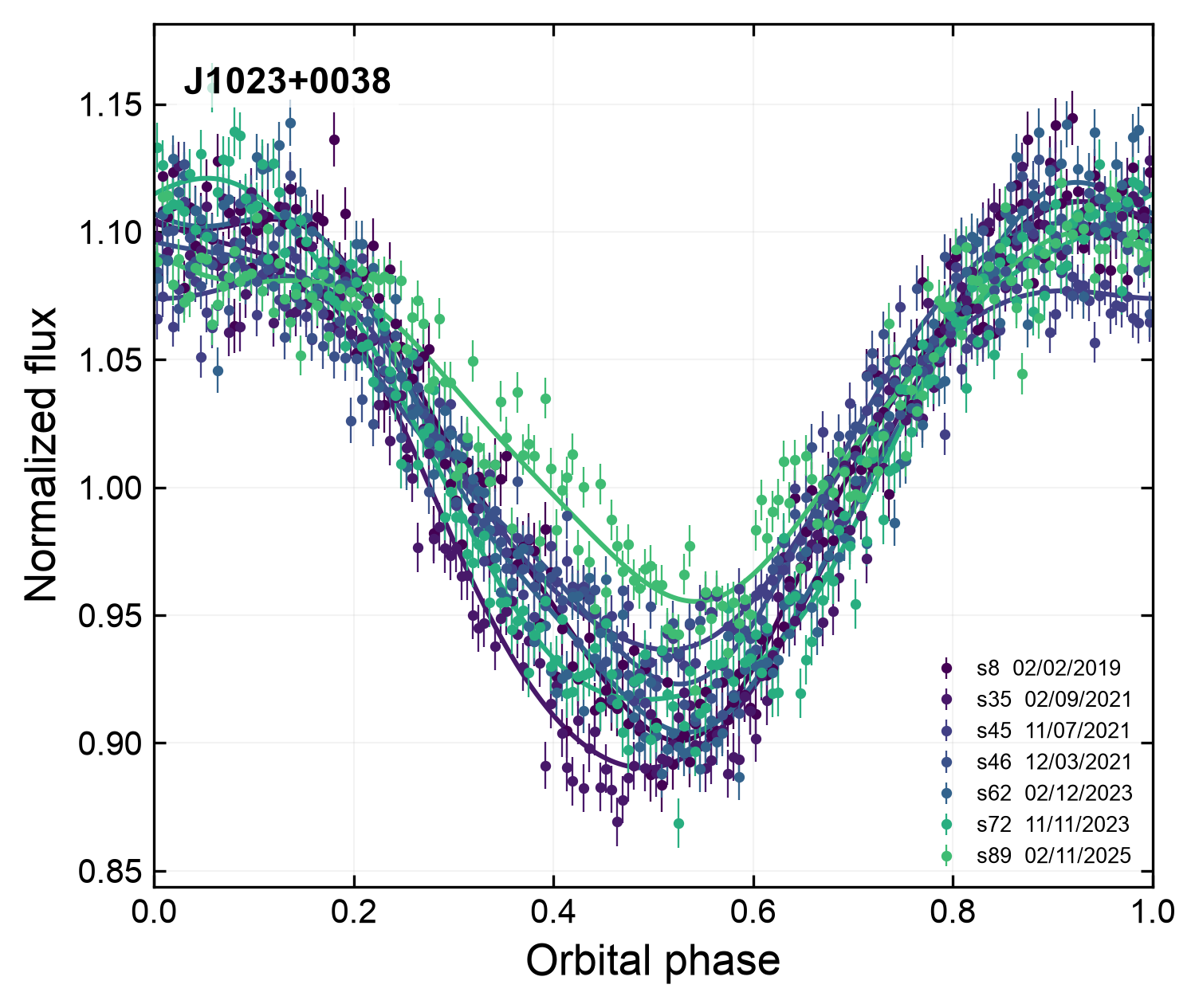}
    
    \vspace{2pt}
    (a) PSR~J1023$+$0038
\end{minipage}
\hfill
\begin{minipage}[t]{0.32\textwidth}
    \centering
    \includegraphics[width=\linewidth]{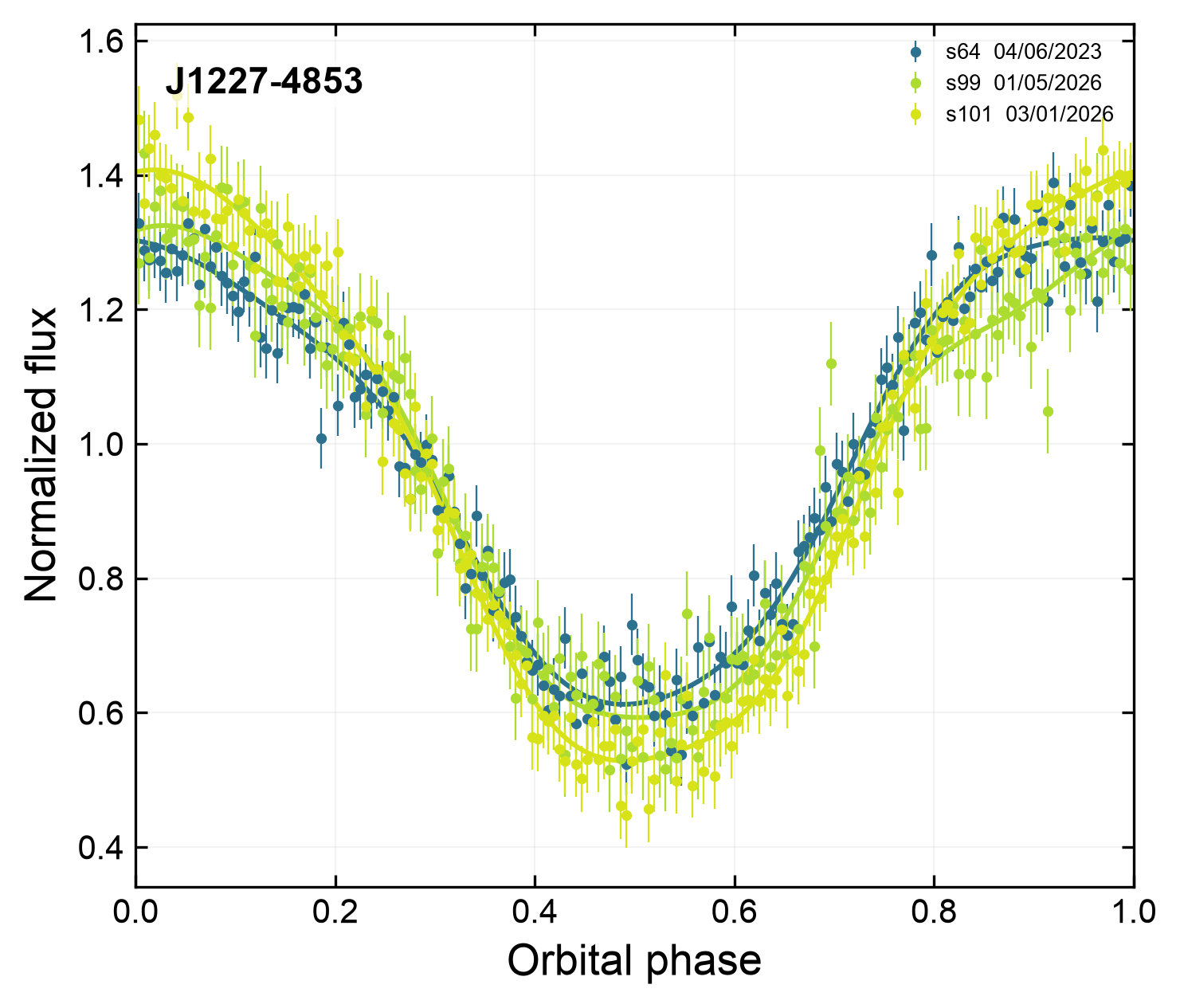}
    
    \vspace{2pt}
    (b) PSR~J1227$-$4853
\end{minipage}
\hfill
\begin{minipage}[t]{0.32\textwidth}
    \centering
    \includegraphics[width=\linewidth]{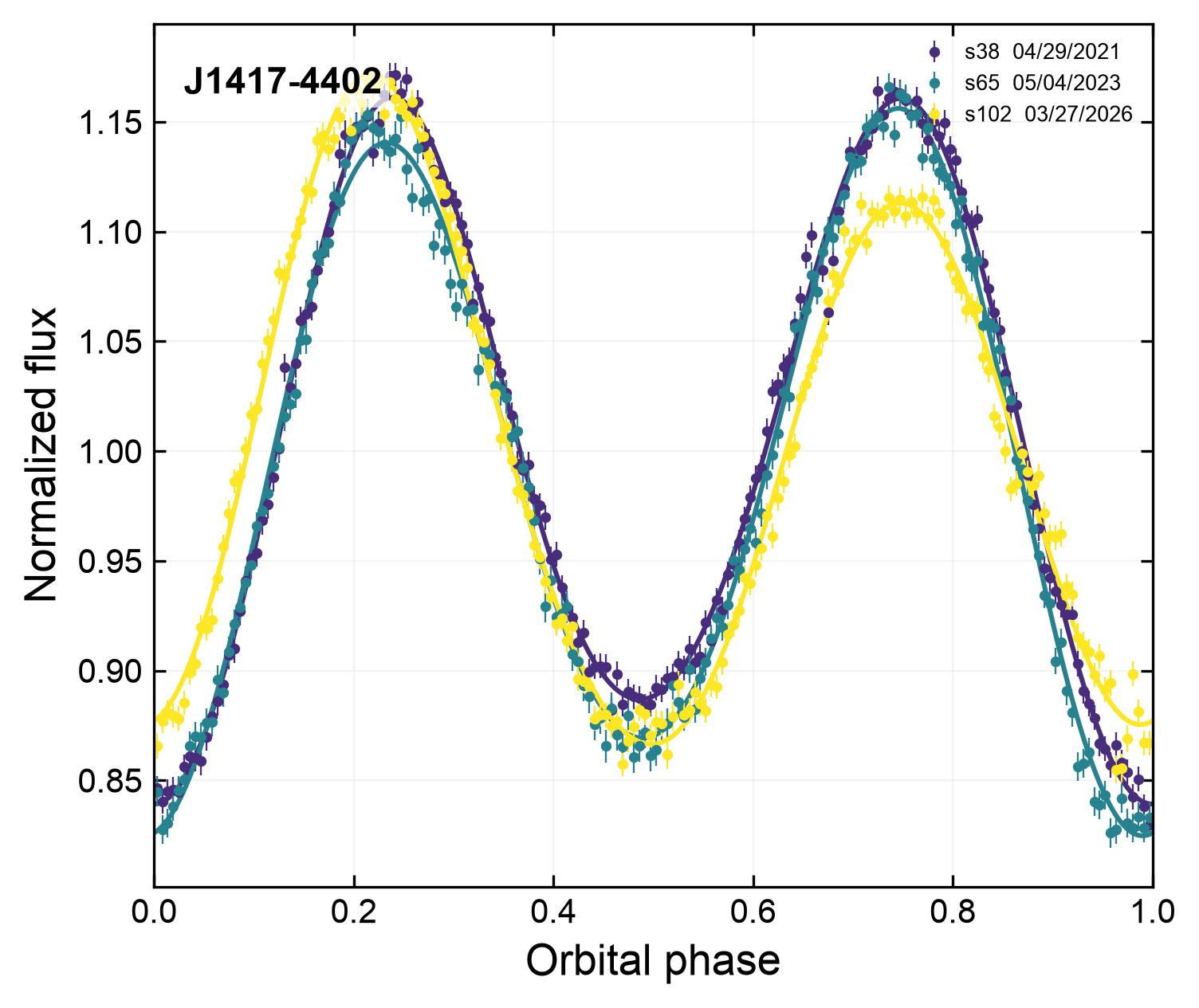}
    
    \vspace{2pt}
    (c) PSR~J1417$-$4402
\end{minipage}

\vspace{4pt}

\begin{minipage}[t]{0.32\textwidth}
    \centering
    \includegraphics[width=\linewidth]{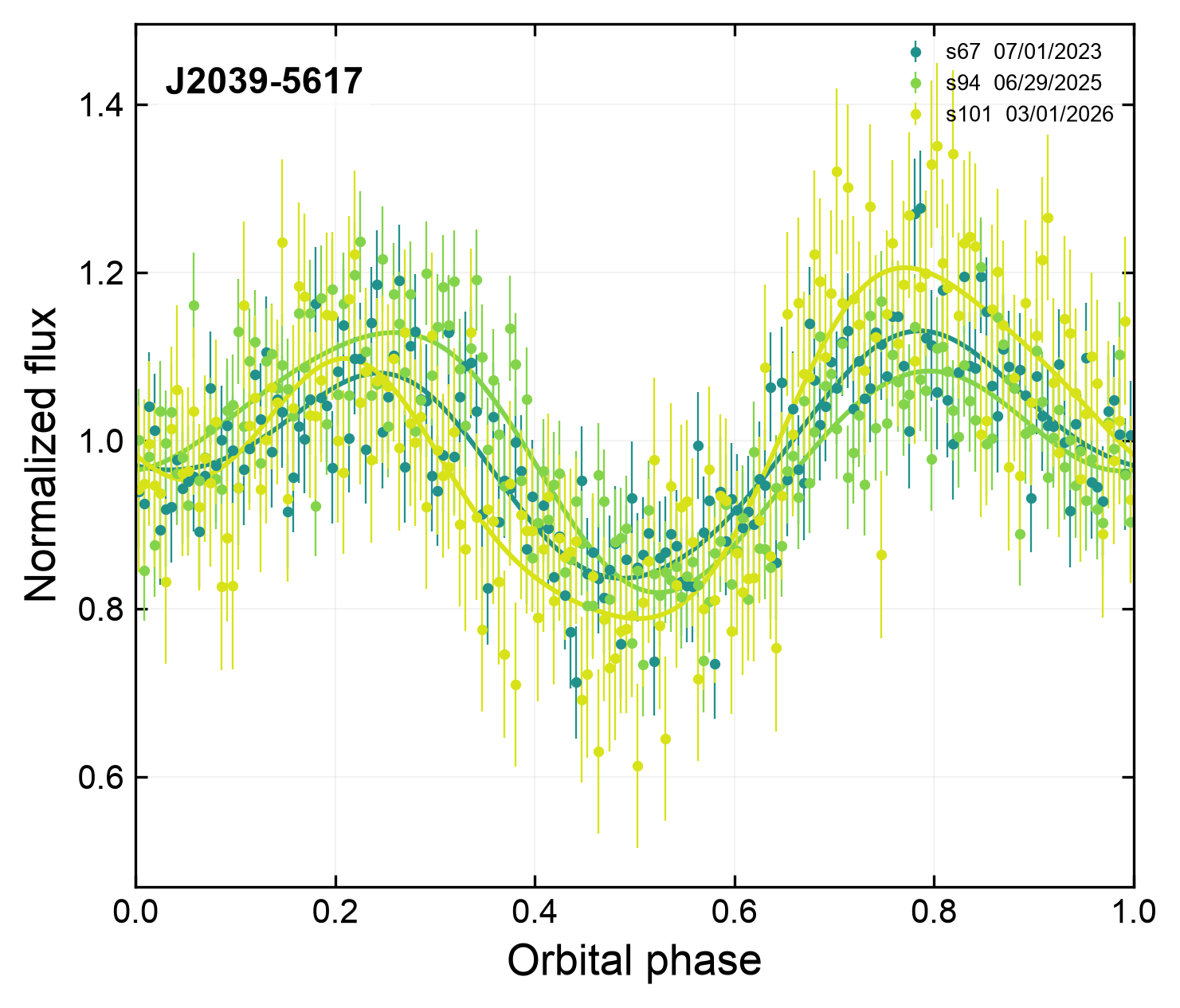}
    
    \vspace{2pt}
    (d) PSR~J2039$-$5617
\end{minipage}
\hspace{0.02\textwidth}
\begin{minipage}[t]{0.32\textwidth}
    \centering
    \includegraphics[width=\linewidth]{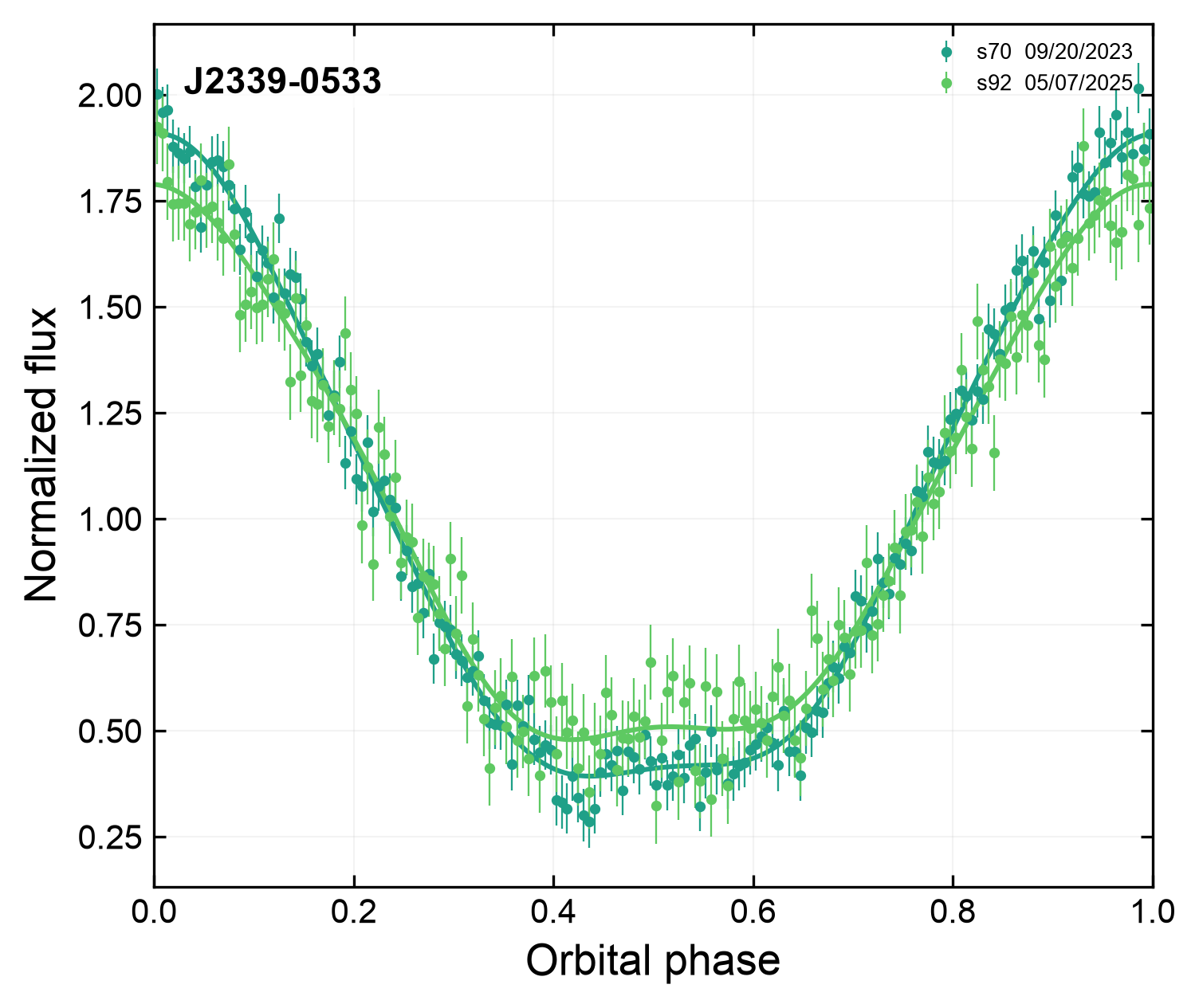}
    
    \vspace{2pt}
    (e) PSR~J2339$-$0533
\end{minipage}

\caption{Binned and phase-folded \textit{TESS} light curves for the individual observing sectors of the five MSP binaries. Different colors denote individual \textit{TESS} sectors, with the corresponding observing dates indicated in each panel. The points with error bars show the phase-binned, median-normalized light curves, while the solid curves represent the Fourier fits to the unbinned data for each sector. Panels (a)--(e) correspond to PSRs~J1023$+$0038, J1227$-$4853, J1417$-$4402, J2039$-$5617, and J2339$-$0533, respectively.}
\label{fig:sector_folded_lc}
\end{figure*}

To examine the long-term evolution of the orbital modulation, we phase-folded each \textit{TESS} sector separately using the adopted orbital periods and superior-conjunction epochs. Each median-normalized, unbinned light curve was fitted with a linear Fourier model containing the orbital-frequency and second-harmonic components. The phase-binned profiles in Figure~\ref{fig:sector_folded_lc} are shown only for visualization. All measurements were obtained from the unbinned data. The full model definitions and fitting procedure are given in Appendix~\ref{app:sector_metrics}, and the sector-resolved measurements are listed in Table~\ref{tab:sector_harmonic_metrics}.

Because PSRs~J1227$-$4853, J2039$-$5617, and J2339$-$0533 have relatively low flux levels and substantial residual scatter, we focus on the more robust multi-epoch changes in modulation amplitude and waveform shape.

Across the available sectors, PSRs~J1023$+$0038, J1227$-$4853, and J2339$-$0533 retain broadly similar orbital waveforms. Their maxima and minima occur at nearly the same orbital phases, with the main differences appearing in the overall modulation amplitude. PSR~J1023$+$0038 remains predominantly single peaked, although its phase-folded light curves show substantial residual variability associated with the accretion-disk state \citep{sln15,prc18,kcv18}. PSR~J1227$-$4853 has the most stable phase structure in the sample, while PSR~J2339$-$0533 shows a modest decrease in modulation amplitude between its two observed sectors.

PSR~J2039$-$5617 shows more pronounced sector-to-sector changes in its double-peaked waveform. In Sector~67, the brighter maximum occurs near $\phi\simeq0.79$, but in Sector~94 the maximum near $\phi\simeq0.25$ becomes brighter. By Sector~101, the original ordering is restored. The maximum near $\phi\simeq0.79$ decreases by $\sim0.048$ in normalized flux from Sector~67 to 94, then increases by $\sim0.121$ from Sector~94 to 101. At the same time, the minimum near $\phi\simeq0.51$ becomes progressively deeper, decreasing by $\sim0.019$ from Sector~67 to 94 and by a further $\sim0.033$ from Sector~94 to 101. The changing peak ordering, growing asymmetry, and residual scatter cannot be explained by a simple rescaling of a fixed orbital waveform. Instead, they point to changes in the surface-brightness distribution of the companion. More epochs will be needed to determine whether these reversals are transient or recur over longer timescales.

PSR~J1417$-$4402 also undergoes clear changes across its three observed sectors, although the double-peaked modulation and dominant second harmonic persist throughout. Sectors~38 and 65 have similar profiles, with the brighter maximum near $\phi\simeq0.74$ and the deeper minimum near $\phi\simeq0.99$. In Sector~102, the brighter maximum shifts to near $\phi\simeq0.23$, while the deeper minimum moves to near $\phi\simeq0.49$. Both the maxima and minima therefore reverse their relative depths, despite no comparably large change in the total modulation amplitude. Relative to Sectors~38 and 65, the maximum near $\phi\simeq0.75$ decreases by $\sim0.043$--$0.048$ in normalized flux, while the minimum near $\phi\simeq0.99$ brightens by $\sim0.036$--$0.051$. The maximum near $\phi\simeq0.25$ increases more modestly, by $\sim0.011$--$0.030$. These changes point to an evolving, non-axisymmetric surface-brightness distribution on the companion. We therefore use Sectors~38 and 65 to constrain the basic binary configuration and treat Sector~102 separately as evidence for time-dependent surface-brightness evolution in Section~\ref{sec:j1417_sector102}.

\begin{table*}[!htp]

\centering

\footnotesize

\caption{Spin and Orbital Parameters of the Five Pulsars in Our Sample.}

\label{tab:2}

\vspace{0.5em}

\setlength{\tabcolsep}{3pt}
\renewcommand{\arraystretch}{1.15}

\resizebox{\textwidth}{!}{%
\begin{tabular}{lccccc}

\toprule

Parameter
& J1023$+$0038
& J1227$-$4853
& J1417$-$4402
& J2039$-$5617
& J2339$-$0533 \\

\midrule

\multicolumn{6}{c}{\textbf{Spin and Dispersion Parameters}} \\

\midrule

$P_{\mathrm{spin}}$ (ms)
& 1.6879874702211(3)\textsuperscript{[1]}
& 1.686375410273(11)\textsuperscript{[4]}
& 2.6642160(4)\textsuperscript{[7]}
& 2.6509071060648(5)\textsuperscript{[9]}
& 2.8842267415473(2)\textsuperscript{[11]} \\

$\dot{P}_{\mathrm{spin}}$ ($10^{-20}\,\mathrm{s\,s^{-1}}$)
& 0.6930(9)\textsuperscript{[1]}
& 1.11(11)\textsuperscript{[4]}
& \nodata
& 1.4164(4)\textsuperscript{[9]}
& 1.4102(6)\textsuperscript{[11]} \\

$\dot{\nu}$ ($10^{-15}\,\mathrm{Hz\,s^{-1}}$)
& $-2.432(3)$\textsuperscript{[1]}
& $-3.9(4)$\textsuperscript{[4]}
& \nodata
& $-2.0155(6)$\textsuperscript{[9]}
& $-1.6952(8)$\textsuperscript{[11]} \\

DM ($\mathrm{pc\,cm^{-3}}$)
& 14.3308\textsuperscript{[1]}
& 43.4235(7)\textsuperscript{[4]}
& 55.00(3)\textsuperscript{[7]}
& 24.57(3)\textsuperscript{[10]}
& 8.717(4)\textsuperscript{[12]} \\

\midrule

\multicolumn{6}{c}{\textbf{Binary Orbital Parameters (Literature)}} \\

\midrule

$P_{\mathrm{orb}}$ (d)
& 0.1980963569(3)\textsuperscript{[1]}
& 0.287887519(1)\textsuperscript{[4]}
& 5.37372(3)\textsuperscript{[7]}
& 0.227979805(3)\textsuperscript{[9]}
& 0.1930984018(3)\textsuperscript{[11]} \\

$t_0$ ($\mathrm{BJD}_{\mathrm{TDB}}$)
& 2455590.64640876\textsuperscript{[15]} 
& 2457470.28186884\textsuperscript{[15]} 
& $2457067.605\pm0.024$\textsuperscript{[8]}
& 2456885.63796575\textsuperscript{[15]} 
& 2455792.56303413\textsuperscript{[15]}  \\

$i$ ($^\circ$)
& $42\pm2$\textsuperscript{[1]}
& $46$--$65$\textsuperscript{[6]}
& $58\pm2$\textsuperscript{[8]}
& $>60$\textsuperscript{[9]}
& $69.3\pm2.3$\textsuperscript{[13]} \\

$e$
& $0$\textsuperscript{[1]} (fixed)
& $0$\textsuperscript{[4]} (assumed)
& $0$\textsuperscript{[7]} (assumed)
& $0$\textsuperscript{[9]} (assumed)
& $(2.1\pm0.1)\times10^{-4}$\textsuperscript{[11]} \\

$a$ ($R_\odot$)
& $1.78\pm0.06$
& $2.12$--$2.22$
& $16.45$--$17.50$
& $1.69$--$1.92$
& $1.70\pm0.03$ \\

$M_{\mathrm{psr}}$ ($M_\odot$)
& $1.71\pm0.16$\textsuperscript{[14]}
& $\sim1.4$\textsuperscript{[6]} (assumed)
& $1.77$--$2.13$\textsuperscript{[7]}
& $1.1$--$1.6$\textsuperscript{[9]}
& $1.47\pm0.09$\textsuperscript{[13]} \\

$M_{\mathrm{comp}}$ ($M_\odot$)
& $0.23\pm0.02$\textsuperscript{[2,14]}
& $0.15$--$0.36$\textsuperscript{[6]}
& $0.33\pm0.03$\textsuperscript{[7]}
& $0.15$--$0.22$\textsuperscript{[9]}
& $0.30\pm0.02$\textsuperscript{[13]} \\

Companion type
& G5-type\textsuperscript{[3]}
& G5--F5\textsuperscript{[5,6]}
& evolved G/K giant\textsuperscript{[8]}
& late-type nondegenerate\textsuperscript{[9]}
& low-mass MS\textsuperscript{[13]} \\

\midrule

\multicolumn{6}{c}{\textbf{Binary Orbital Parameters (This Work)}} \\

\midrule

$P_{\mathrm{orb}}$ (d)
& $0.198097\pm0.000015$
& $0.287889\pm0.000050$
& $5.373721^{+0.000046}_{-0.000048}$\textsuperscript{$\ast$}
& $0.2279820^{+0.0000028}_{-0.0000026}$\textsuperscript{$\ast$}
& $0.193099\pm0.000006$ \\

$t_0$ ($\mathrm{BJD}_{\mathrm{TDB}}$)
& \nodata
& \nodata
& $2459335.332421^{+0.009919}_{-0.009918}$\textsuperscript{$\ast$}
& $2460126.590623^{+0.008318}_{-0.008454}$\textsuperscript{$\ast$}
& \nodata \\

\bottomrule

\end{tabular}
}
\vspace{0.6em}

\begin{minipage}{\textwidth}

\footnotesize

{\raggedright
\textbf{Notes.}
The parameter $a$ is the total orbital semi-major axis, calculated from the literature orbital period and component masses using Kepler's third law. For systems with reported mass ranges, the corresponding range in $a$ is listed. The quoted uncertainties were propagated from the component masses. These literature-based values are independent of the orbital separation derived from our PHOEBE modeling of PSR~J1417$-$4402 in Section~\ref{sec:j1417_phoebe}, which uses the component masses inferred from our joint light-curve fit. For the literature entries, the $t_0$ values for all systems except PSR~J1417$-$4402 were derived from the 3PC $T_{\mathrm{asc}}$ epochs as $t_0=T_{\mathrm{asc}}+0.75P_{\mathrm{orb}}+2400000.5$, where $T_{\mathrm{asc}}$ is expressed as $\mathrm{MJD}_{\mathrm{TDB}}$. Values marked with $^{\ast}$ in the ``This Work'' section were obtained from the two-harmonic fits described in Section~\ref{sec:orbital_variability}. References: [1]~\citealt{akh13}; [2]~\citealt{slr19}; [3]~\citealt{ta05}; [4]~\citealt{rrb15}; [5]~\citealt{dcm14}; [6]~\citealt{mpb15}; [7]~\citealt{crr16}; [8]~\citealt{scc15}; [9]~\citealt{cnv20}; [10]~\citealt{cms21}; [11]~\citealt{phc15}; [12]~\citealt{rpp20}; [13]~\citealt{krf20}; [14]~\citealt{dab12}; [15]~\citealt{saa23}.}

\end{minipage}

\end{table*}

\section{Photometric Modeling of the Companion in \texorpdfstring{PSR~J1417$-$4402}{PSR J1417-4402}}
\label{sec:photometric_modeling}

The double-peaked optical modulation of PSR~J1417$-$4402 is consistent with a tidally distorted companion. We combined broadband spectral energy distribution (SED) fitting with orbital light-curve modeling to constrain the companion properties and separate the persistent ellipsoidal modulation from the time-dependent asymmetry seen in the latest \textit{TESS} sector.

\subsection{Companion Properties}
\begin{figure}[!htbp]
\centering
\includegraphics[width=0.75\textwidth]{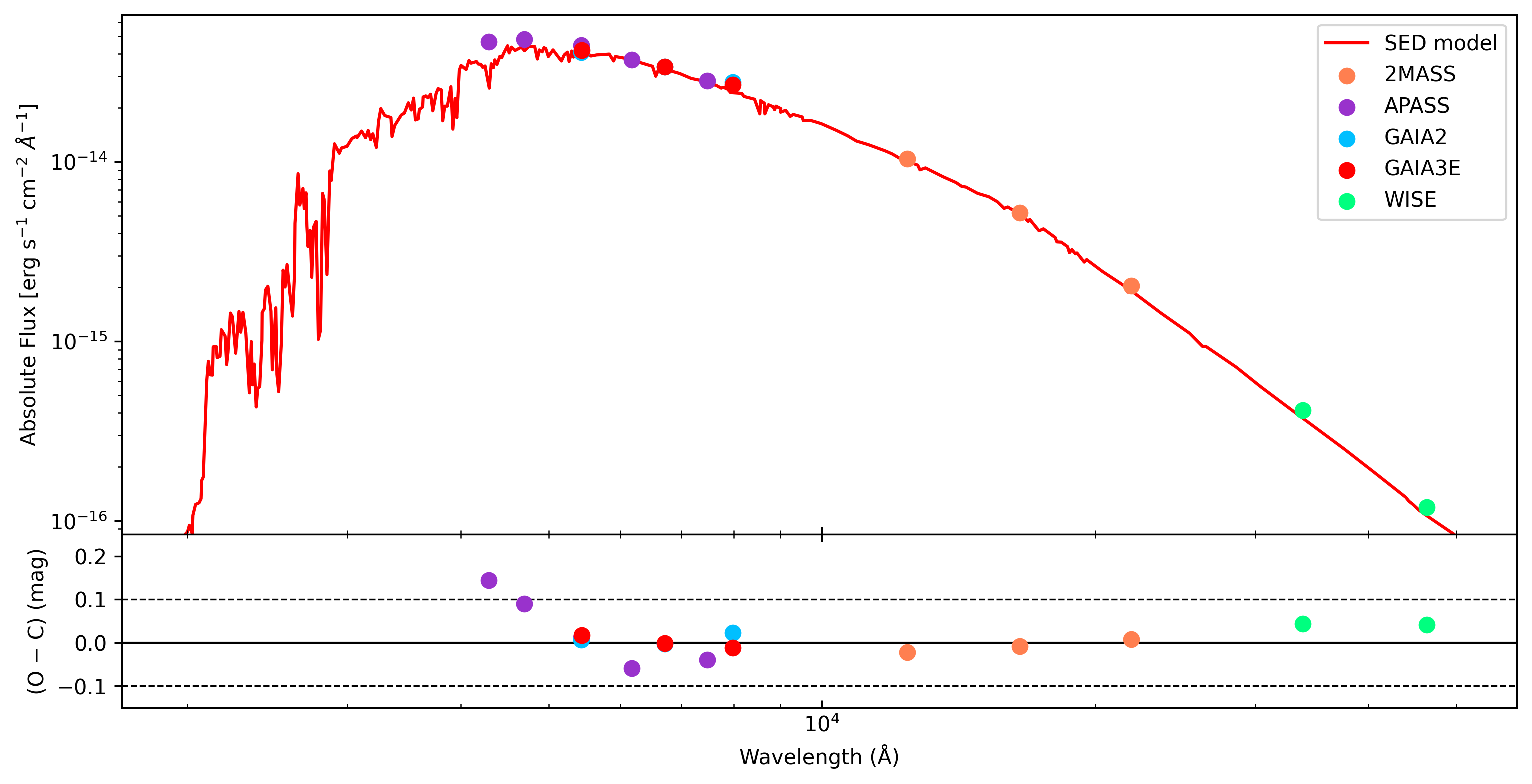}
\caption{Spectral energy distribution of PSR~J1417$-$4402 fitted with \texttt{SPEEDYFIT}. Colored symbols denote photometric measurements from different surveys and filters, and the solid curve represents the best-fitting reddened stellar-atmosphere model. The lower panel shows the differential magnitude residuals ($O-C=m_{\rm obs}-m_{\rm model}$) for the individual photometric passbands.}
\label{fig:SED}
\end{figure}

We constructed the spectral energy distribution of PSR~J1417$-$4402 using broadband photometry retrieved from VizieR \citep{obm00}: APASS ($B$, $V$, $g'$, $r'$, and $i'$), Gaia ($G$, $G_{\mathrm{BP}}$, and $G_{\mathrm{RP}}$), 2MASS ($J$, $H$, and $K_s$), and WISE ($W1$--$W4$). The WISE $W3$ and $W4$ measurements were excluded from the likelihood because their data quality was insufficient for reliable SED fitting. The resulting spectral energy distribution is shown in Figure~\ref{fig:SED}.

We fitted the photometry with \texttt{SPEEDYFIT}\footnote{\url{https://github.com/vosjo/speedyfit}} \citep{vod12,von13,vov17,vpb21,jor25}. The input photometry combines measurements from different surveys with their corresponding photometric systems and zero-point calibrations. The APASS $B$ and $V$ magnitudes are expressed in the Vega system, whereas the APASS $g'$, $r'$, and $i'$ magnitudes are expressed in the AB system. The Gaia $G$, $G_{\mathrm{BP}}$, and $G_{\mathrm{RP}}$ magnitudes are calibrated using the Gaia photometric system and its corresponding Vega-based zero points. The 2MASS $J$, $H$, and $K_s$ and WISE $W1$--$W4$ magnitudes are expressed in the Vega system. We converted the observed magnitudes and their uncertainties into physical flux densities using the corresponding passband zero points. The synthetic fluxes were calculated by integrating the model spectrum over the corresponding filter transmission curves. The SED fitting was performed using the flux densities and their uncertainties.

The magnitude residuals are defined as
\begin{equation}
O-C=m_{\rm obs}-m_{\rm model}
=-2.5\log_{10}\left(\frac{F_{\rm obs}}{F_{\rm model}}\right),
\label{eq:sed_residual}
\end{equation}
where $F_{\rm obs}$ and $F_{\rm model}$ denote the observed and synthetic flux densities, respectively. The residuals are calculated separately for each passband using its corresponding photometric calibration.

\subsection{Binary Light-Curve Modeling}
\label{sec:j1417_phoebe}
As shown in Figure~\ref{fig:sector_folded_lc}(c), Sectors~38 and 65 have similar, approximately symmetric double-peaked light curves. We therefore modeled them jointly with \texttt{PHOEBE} \citep{kad20}. Both light curves were folded using the adopted orbital period and superior-conjunction epoch. The model assumes a circular orbit and synchronous rotation and includes Roche geometry, tidal deformation, gravity darkening, limb darkening, irradiation, and changes in the projected area of the companion.

We fitted the orbital inclination, companion mass, companion radius, and effective temperature simultaneously. The mass ratio, defined as $q=M_{\mathrm{comp}}/M_{\mathrm{psr}}$, was fixed at $q=0.171$ following \citet{crr16}, who combined the radio pulsar orbit with the optical radial-velocity solution. We applied Gaussian priors to the companion radius, surface gravity, and effective temperature using the posterior constraints from the SED analysis. The likelihood also included the spectroscopic measurements $K_{2}=115.7\pm1.1~\mathrm{km\,s^{-1}}$ and $v_{\mathrm{rot}}\sin i=33.6\pm0.7~\mathrm{km\,s^{-1}}$ from \citet{scc15}, both treated as Gaussian constraints. A single systematic-error term, shared by Sectors~38 and 65, was added to account for residual differences between the model and the data.

\begin{figure*}[!htbp]
\centering

\begin{subfigure}[t]{0.49\textwidth}
    \centering
    \includegraphics[width=\linewidth]{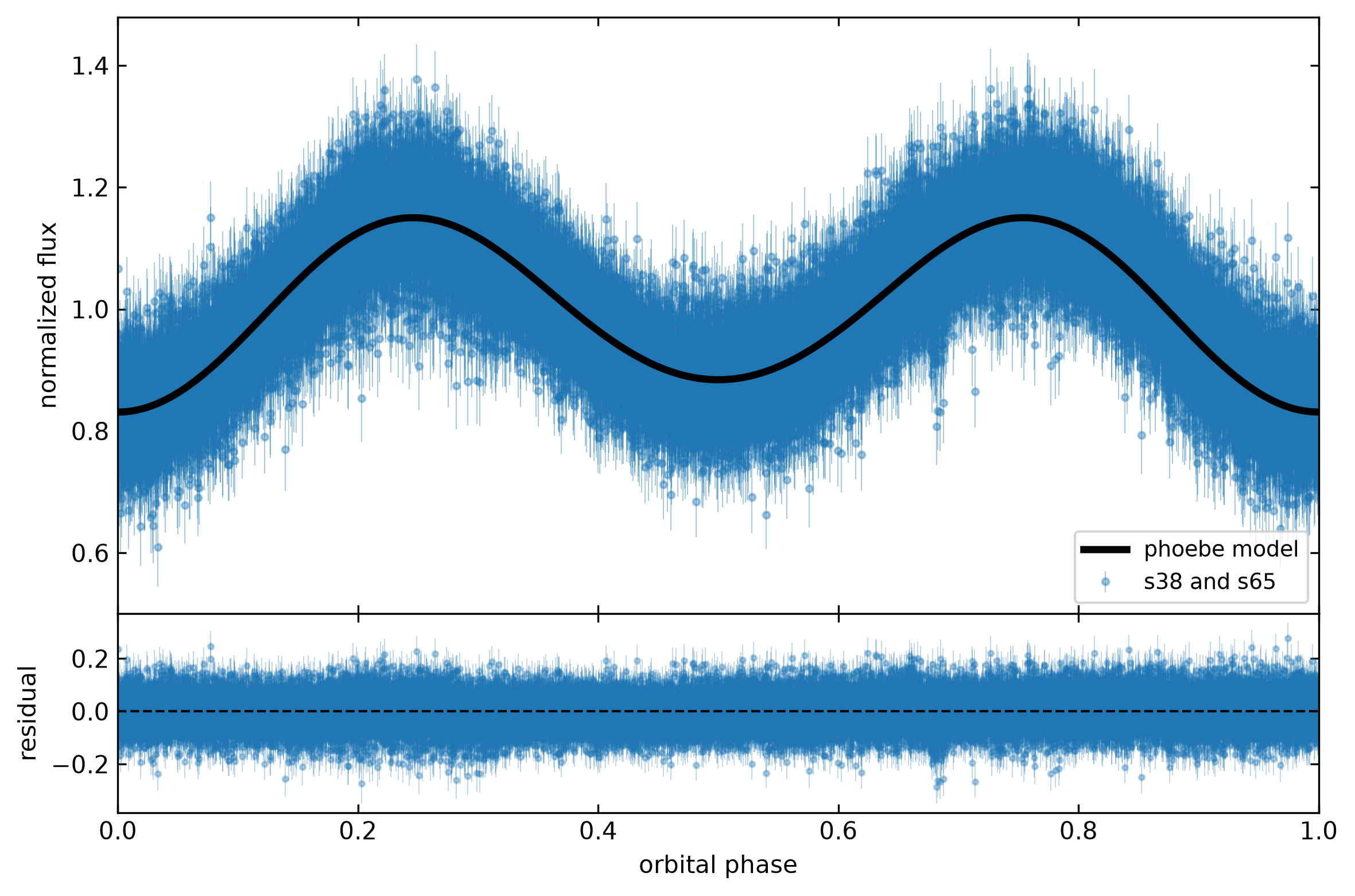}
    \caption{Sectors~38 and 65.}
    \label{fig:phoebe_joint_fit}
\end{subfigure}
\hfill
\begin{subfigure}[t]{0.49\textwidth}
    \centering
    \includegraphics[width=\linewidth]{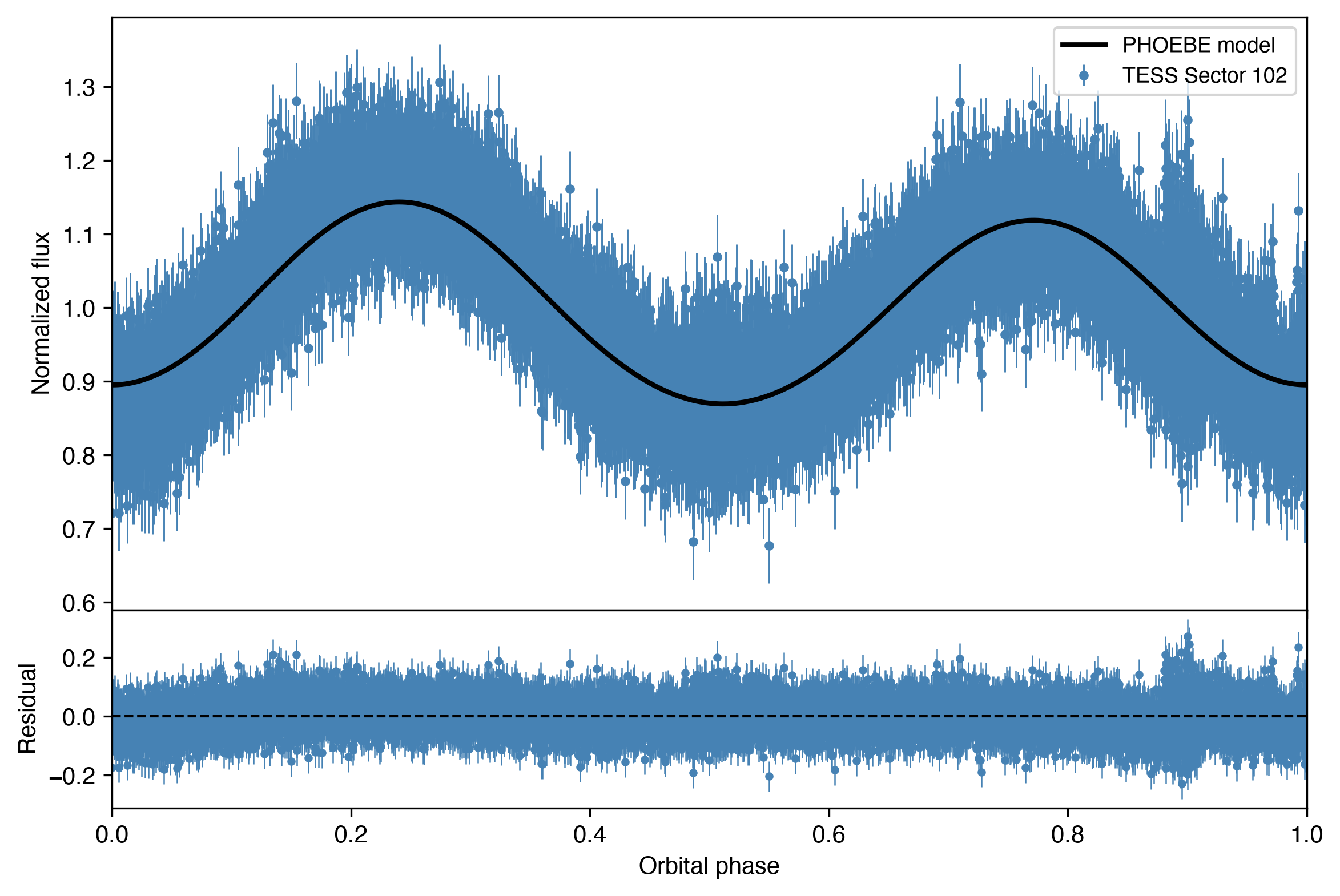}
    \caption{Sector~102.}
    \label{fig:sector102_phoebe}
\end{subfigure}

\caption{Phase-folded, normalized \textit{TESS} light curves of PSR~J1417$-$4402 and their best-fitting \texttt{PHOEBE} models. Panel (a) shows the joint fit to Sectors~38 and 65 using the binary model, while panel (b) shows the fit to Sector~102 after introducing a localized cool spot on the companion surface. In the upper panels, the blue points show the observed light curves and the black curves represent the best-fitting models. The corresponding residuals are shown in the lower panels, with the horizontal dashed lines indicating zero residual.}
\label{fig:phoebe_modeling}
\end{figure*}

The joint model reproduces the dominant double-peaked waveform and its overall amplitude in both sectors, supporting a common underlying binary geometry (Figure~\ref{fig:phoebe_modeling}(a)). Under the adopted binary model and prior assumptions, the marginalized posteriors give $i=65.93^{+0.20}_{-0.21}{}^\circ$, $M_{\mathrm{comp}}=0.2657^{+0.0013}_{-0.0012}~M_\odot$, $M_{\mathrm{psr}}=1.5537^{+0.0077}_{-0.0072}~M_\odot$, $R_{\mathrm{comp}}=3.711^{+0.010}_{-0.014}~R_\odot$, and $T_{\mathrm{eff}}=4567^{+124}_{-101}~\mathrm{K}$.

The inferred parameters and their uncertainties are obtained under the adopted binary model, fixed mass ratio, SED and spectroscopic constraints, and assumed surface-brightness and noise models. The inferred inclination is higher than the earlier estimate of $58\pm2^\circ$ from \citet{scc15}. For fixed radial-velocity constraints and mass ratio, the component masses scale approximately as $\sin^{-3} i$, so the larger inclination naturally gives lower masses than in that earlier solution. The later no-disk model of \citet{sss18}, in which the Roche-lobe filling factor was allowed to vary, gave $i=64.2^{+5.0}_{-7.8}{}^\circ$ and $M_{\mathrm{psr}}=1.62^{+0.43}_{-0.17}~M_\odot$. Our results fall within those intervals.

The inferred orbital separation is $a=15.761^{+0.026}_{-0.024}~R_\odot$, and the companion's volume-equivalent Roche-lobe radius is $R_{\mathrm{L}}=3.799^{+0.006}_{-0.006}~R_\odot$. Their ratio gives a filling factor of $f_{\mathrm{fill}}=0.977^{+0.002}_{-0.004}$, showing that the companion is very close to filling its Roche lobe.

\begin{figure*}[!htbp]
\centering
\includegraphics[width=0.6\textwidth]{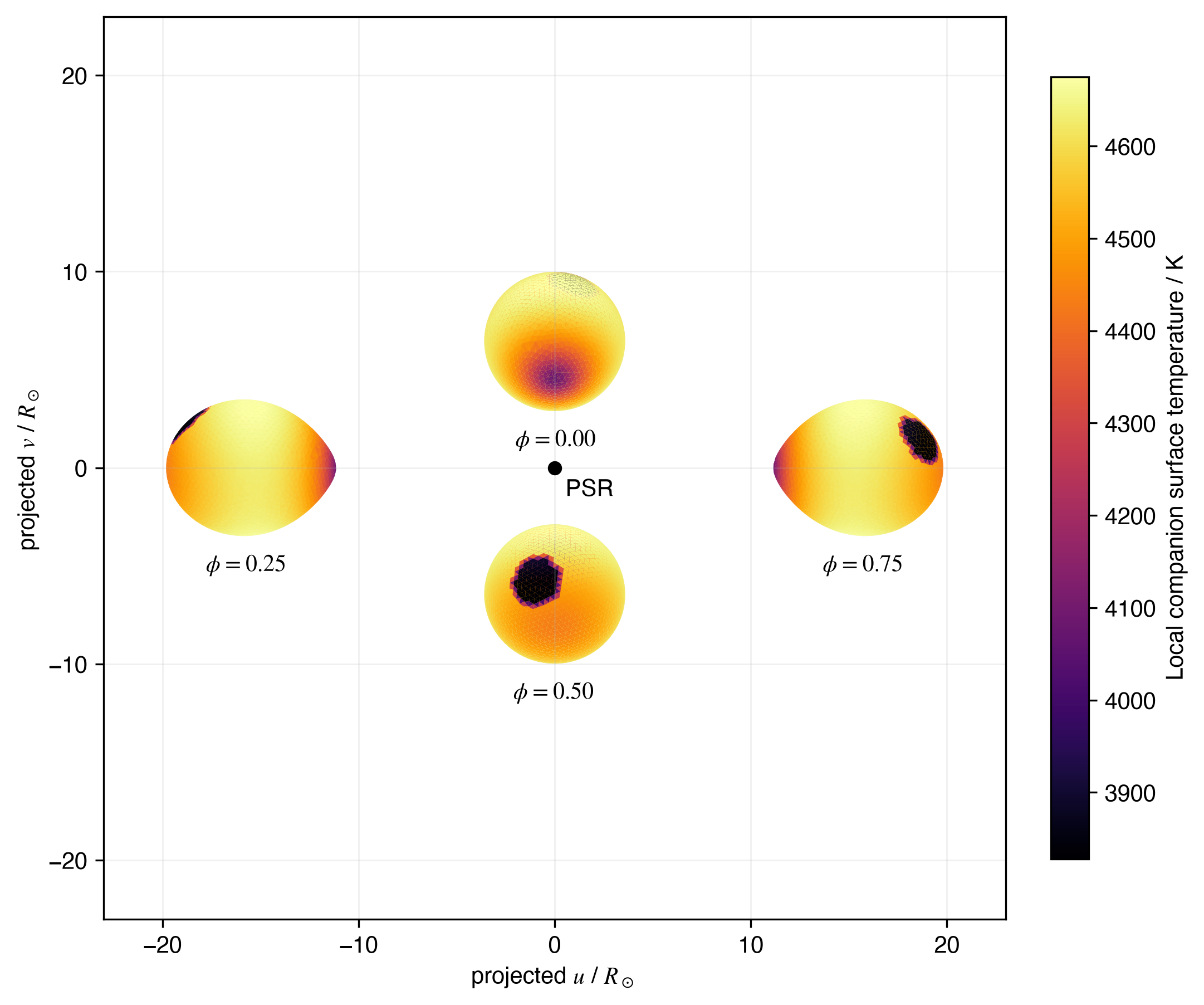}
\caption{Projected companion surface in the best-fitting \texttt{PHOEBE} cool-spot model for Sector~102 of PSR~J1417$-$4402 at orbital phases $\phi=0.00$, 0.25, 0.50, and 0.75.}
\label{fig:phoebe_mesh}
\end{figure*}

\subsection{Modeling the Asymmetric Modulation}
\label{sec:j1417_sector102}

When the binary parameters inferred from the joint fit to Sectors~38 and 65 are applied to Sector~102, substantial phase-dependent residuals remain. The same static binary configuration therefore does not reproduce the Sector~102 waveform, pointing to an additional, time-dependent surface-brightness component on the companion.

Cool starspots are observed on magnetically active late-type subgiants and giants, where rotational variability can be affected by low-temperature surface regions \citep{ber05,zzy23}. Starspots can also produce asymmetric light curves in close binary systems \citep{mlz23}. Long-term Doppler-imaging and \textit{TESS} eclipse-mapping studies have identified multiple cool spots with complex spatial distributions on evolved active stars, often at temperatures well below that of the surrounding photosphere \citep{hil19,xia20,ola25}. The companion of PSR~J1417$-$4402 is an evolved star whose rotation is consistent with tidal synchronization \citep{scc15,sss18}. Its synchronized rotation and evolved stellar structure provide a physical context for magnetic activity and the formation of cool starspots.

Previous optical observations of PSR~J1417$-$4402 indicate weak irradiation-induced heating \citep{scc15,sss18}. The Sector~102 light curve is characterized primarily by an asymmetry between the two orbital maxima. We therefore modeled the additional surface-brightness structure using a cool starspot on the companion.

Keeping the binary parameters from the joint fit to Sectors~38 and 65 fixed, we added a single spot to the companion when fitting the Sector~102 light curve. The spot angular radius, latitude, longitude, and effective temperature were allowed to vary. The fit gives $r_{\mathrm{spot}}=19.56^{+0.70}_{-0.34}{}^\circ$, $b_{\mathrm{spot}}=33.96^{+0.73}_{-1.23}{}^\circ$, $\ell_{\mathrm{spot}}=162.39^{+0.59}_{-0.81}{}^\circ$, and $T_{\mathrm{spot}}=3863.67^{+41.65}_{-9.88}~\mathrm{K}$. This temperature is lower than the effective temperature of the unperturbed companion inferred from Sectors~38 and 65, as expected for a cool spot. The model reproduces the main asymmetry of the Sector~102 double-peaked light curve. Figure~\ref{fig:phoebe_modeling}(b) shows the fit and residuals, and Figure~\ref{fig:phoebe_mesh} shows the corresponding projected surface structure.

In the adopted \texttt{PHOEBE} model, the companion rotates synchronously with the orbital motion (\texttt{syncpar}=1), and the cool spot is fixed in the co-rotating reference frame, with constant position, size, and temperature throughout the Sector~102 fitting interval. This assumption describes the surface-brightness distribution during the approximately 25-day observing epoch, which covers about 4.65 orbital cycles. While Sectors~38 and 65 exhibit similar light-curve profiles, Sector~102 shows a reversal in the relative heights of the maxima and depths of the minima, indicating changes in the companion's surface-brightness distribution over the multi-year observational baseline. Previous studies have documented both persistent and evolving starspot structures on active stars \citep{dhh15,shh94,kcs15,gch17}. In addition to cool spots, asymmetric heating may arise from pulsar-wind energy reprocessing in an intrabinary shock \citep{rs16}, magnetic channeling of energetic particles toward the companion's magnetic poles \citep{sr17}, or heat redistribution through diffusion and convection in the stellar envelope \citep{vkb20}.

Magnetic activity and pulsar-companion interactions can produce complex surface-brightness structures, including cool starspots and localized hot regions. For tidally synchronized companions, the shorter orbital periods of PSRs J1023$+$0038, J1227$-$4853, and J2339$-$0533 imply faster rotation than that of PSR J1417$-$4402. However, magnetic activity also depends on the stellar internal structure and convective properties, with the Rossby number providing a more appropriate measure of the rotation-activity relationship, particularly in the saturated regime \citep{wnw18}. In the saturated regime, a further increase in rotation rate does not necessarily lead to a corresponding increase in magnetic activity. Thus, orbital period alone is insufficient to predict either the level of magnetic activity or the detectability of starspots. Previous studies have reported asymmetric heating in J1023$+$0038 and J1227$-$4853, as well as localized hot regions in J2339$-$0533 that evolve over long-term observational baselines \citep{sbc21,krf20}.

The absence of a clearly identifiable cool-spot signature in the \textit{TESS} light curves of PSRs J1023$+$0038, J1227$-$4853, and J2339$-$0533 does not necessarily imply that their companions lack starspots or magnetic activity. The photometric detectability of starspots depends not only on their physical presence but also on their sizes, temperature contrasts, and locations on the stellar surface. Furthermore, the observed spot signatures may be diluted or masked by irradiation-induced modulation, ellipsoidal variability, and intrinsic photometric scatter. Therefore, the lack of an obvious cool-spot signature in these systems should be interpreted as a limitation of photometric detectability rather than evidence for the absence of magnetic activity.

Starspots can persist over timescales much longer than individual \textit{TESS} observing intervals, making their evolution difficult to resolve with short-baseline photometry. Accordingly, our PHOEBE modeling treats the cool spot on the companion of PSR J1417$-$4402 as a fixed surface feature in the co-rotating frame during the Sector 102 observations, providing a single-epoch description of its surface-brightness distribution. The observed spot signatures therefore reflect the combined effects of spot properties, stellar geometry, and the relative contributions of pulsar-induced heating and ellipsoidal modulation \citep{san17,walk13,basri20}.

\section{Summary and Conclusions}
\label{sec:conclusion}

We analyzed multi-epoch \textit{TESS} photometry of five spider MSP binaries using full-baseline generalized Lomb--Scargle periodograms, phase-folded light curves, and harmonic modeling. For PSRs~J1023$+$0038, J1227$-$4853, and J2339$-$0533, the dominant periodogram peaks occur at the orbital frequency. In PSR~J1023$+$0038, the recovered period agrees with the precise radio-timing value, showing that the orbital modulation remains detectable despite strong aperiodic optical variability.

The different light-curve morphologies primarily reflect the relative contributions of pulsar-induced heating and ellipsoidal modulation. The single-peaked profiles of PSRs~J1023$+$0038, J1227$-$4853, and J2339$-$0533 are dominated by orbital-frequency variations associated with the changing visibility of the irradiated hemisphere, whereas the double-peaked profiles of PSRs~J1417$-$4402 and J2039$-$5617 indicate substantial contributions from ellipsoidal modulation, with the second harmonic being particularly dominant in J1417$-$4402. Additional surface-brightness inhomogeneities, including localized hot regions and cool starspots, can further modify the observed waveforms.

PSRs~J1417$-$4402 and J2039$-$5617 behave differently. Their strongest periodogram features occur near $P_{\mathrm{orb}}/2$, with the second harmonic dominating the optical waveform. A phase-locked model containing the orbital-frequency and second-harmonic terms gives $P_{\mathrm{orb}}=5.373721^{+0.000046}_{-0.000048}$ and $0.2279820^{+0.0000028}_{-0.0000026}$~days, respectively, in agreement with their independently measured orbital periods. These two systems show that the strongest photometric periodogram peak can correspond to a harmonic rather than to the orbital period itself when ellipsoidal modulation dominates.

The individual \textit{TESS} sectors also reveal changes in the orbital waveform over time. PSR~J1023$+$0038 shows moderate changes in modulation strength together with substantial residual variability, while PSR~J1227$-$4853 maintains a comparatively stable phase structure. PSR~J2339$-$0533 has a lower fitted modulation amplitude in Sector~92 than in Sector~70, although the strong photometric scatter and different crowding levels make this difference less secure. More pronounced waveform changes are seen in PSRs~J2039$-$5617 and J1417$-$4402. For PSR~J2039$-$5617, the relative heights of the two broad maxima reverse between Sectors~67 and 94 and return to their earlier ordering in Sector~101. For PSR~J1417$-$4402, both the maxima and minima asymmetries reverse in Sector~102, so a single static waveform cannot describe all three epochs.

For PSR~J1417$-$4402, the SED-constrained \texttt{PHOEBE} fit to Sectors~38 and 65 favors a tidally distorted companion that nearly fills its Roche lobe, with $f_{\mathrm{fill}}\simeq0.98$. Applying the same binary configuration to Sector~102 reveals an additional surface-brightness component. A cool-spot model reproduces the main asymmetry, while asymmetric irradiation, intrabinary-shock reprocessing, and heat redistribution provide alternative physical mechanisms for producing similar surface-brightness structures.

Taken together, the multi-epoch \textit{TESS} observations show both the value and the limitations of photometric period searches in spider binaries. They can recover orbital modulation across very different optical states, reveal cases in which harmonics dominate the periodogram, and track changes in the surface-brightness pattern of the companion over time. Continued multiband photometry and spectroscopy will be needed to determine the physical origin and characteristic timescales of these evolving structures.

\begin{acknowledgements}
We thank the anonymous referee for constructive suggestions that improved this paper. This work was supported in part by the National Key R\&D Program of China (Grant No.~2022YFA1603104), the National SKA Program of China (Grant No.~2020SKA0120104), and the National Natural Science Foundation of China (Grant Nos.~U2031119 and 12041301). We acknowledge support from the State Key Laboratory of Radio Astronomy and Technology and thank Jie Liu for helpful discussions and comments on the manuscript. This work made use of publicly available \textit{TESS} data obtained from the Barbara A.~Mikulski Archive for Space Telescopes (MAST) at the Space Telescope Science Institute. All \textit{TESS} light curves analyzed in this work are available from MAST at \href{https://doi.org/10.17909/zpeg-gz12}{doi:10.17909/zpeg-gz12}.
\end{acknowledgements}

\appendix

\section{Harmonic Interpretation of the Orbital Modulation}
\label{app:harmonic_model}

This appendix expands on the phase-locked harmonic model introduced in Section~\ref{sec:orbital_variability} and relates its coefficients to the orbital modulation produced by conjunction asymmetry and ellipsoidal deformation. We keep the same coefficient definitions and adopt the companion's superior conjunction as the phase origin. The orbital-frequency term traces the difference between the two conjunctions and may include heating or other large-scale surface-brightness variations, while the second harmonic is mainly associated with ellipsoidal deformation. The relations below show how these components map onto the conjunction and quadrature fluxes.

At the companion's superior and inferior conjunctions, corresponding to orbital phases $\phi=0$ and $0.5$, Equation~\ref{eq:sim} gives
\begin{equation}
f_{\mathrm{sup}}=A_0+A_1-A_2,
\qquad
f_{\mathrm{inf}}=A_0-A_1-A_2.
\end{equation}
Their difference is
\begin{equation}
f_{\mathrm{sup}}-f_{\mathrm{inf}}=2A_1.
\end{equation}
The sign of $A_1$ therefore sets the direction of the conjunction asymmetry. A positive $A_1$ means that superior conjunction is brighter, while a negative $A_1$ means that it is fainter. Although a positive value can be produced by irradiation of the companion, the sign of $A_1$ by itself does not uniquely determine the physical origin of the asymmetry.

At the two quadratures, $\phi=0.25$ and $0.75$, the model becomes
\begin{equation}
f_{\mathrm{quad}}=A_0+A_2.
\end{equation}
This value is higher than the mean conjunction flux by $2A_2$. Thus, $A_2>0$ raises the flux near quadrature relative to conjunction and produces the double-peaked behavior expected from ellipsoidal modulation. The maxima lie exactly at quadrature only when $A_1=0$.  Otherwise, their phases may shift. Reversing the sign of $A_1$ flips the conjunction asymmetry but leaves the orbital-frequency power unchanged for fixed $|A_1|$.

To describe the balance between the two phase-locked components, we define
\begin{equation}
\eta_{\mathrm{model}}
=
\frac{A_1}{A_2},
\qquad
A_2>0,
\label{eq:etamodel_appendix}
\end{equation}
where the restriction $A_2>0$ is required for $\eta_{\mathrm{model}}$ to be defined, even though the underlying harmonic model allows $A_2\geq0$. The magnitude $|\eta_{\mathrm{model}}|$ measures the strength of the orbital-frequency term relative to the second harmonic, while the sign preserves that of $A_1$ and therefore records the direction of the conjunction asymmetry. If $A_1=0$, then $\eta_{\mathrm{model}}=0$ and the orbital-frequency component vanishes. For nonzero $A_1$, $|\eta_{\mathrm{model}}|$ grows without bound as $A_2$ approaches zero. In the limiting case $A_2=0$, $\eta_{\mathrm{model}}$ is undefined and only the orbital-frequency component remains.

\begin{figure}[!htbp]
\centering
\includegraphics[width=0.75\textwidth]{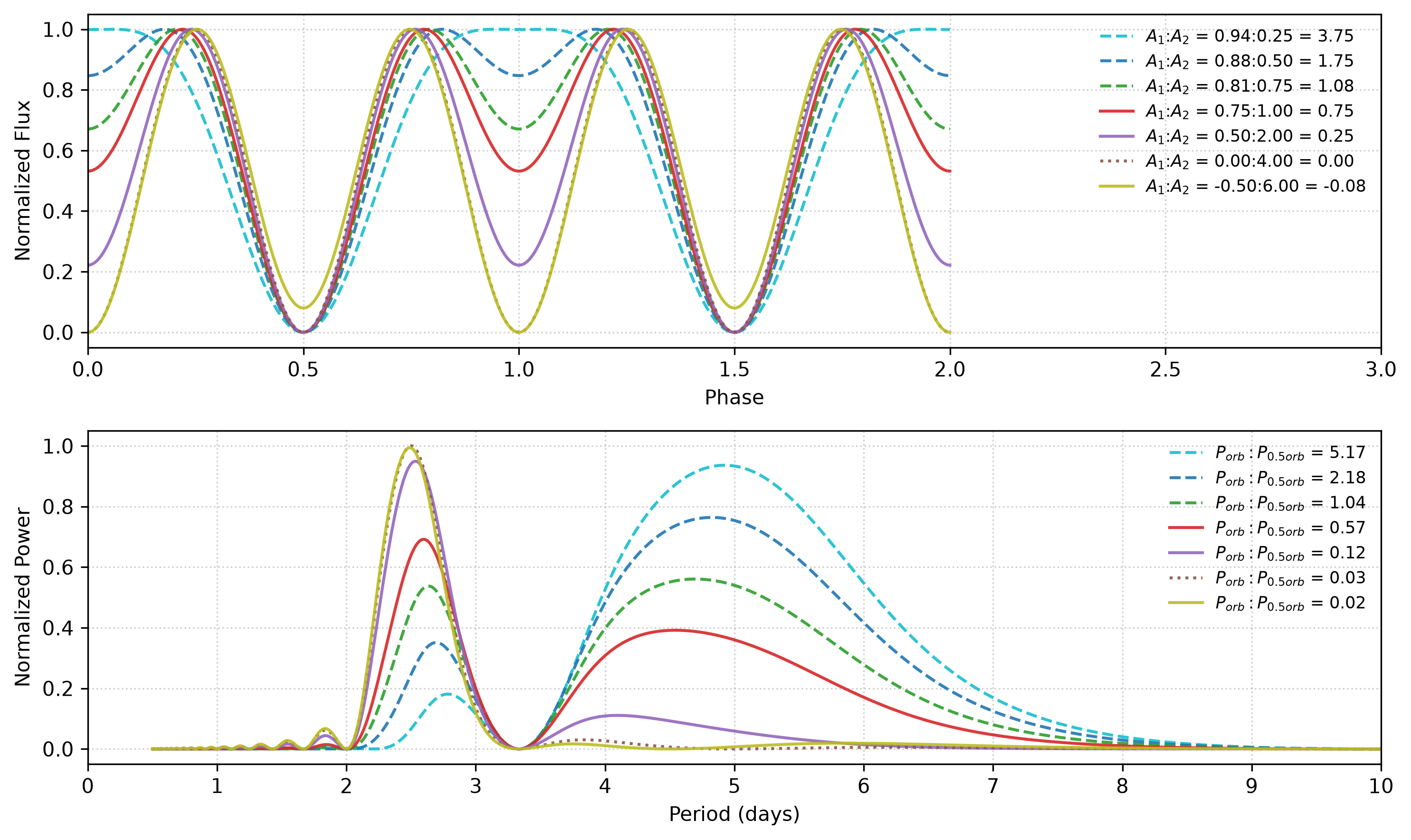}
\caption{Harmonic-model simulations of orbital light curves and their corresponding Lomb--Scargle periodograms. The upper panel shows the simulated orbital light curves for different coefficient pairs $(A_1,A_2)$, while the lower panel shows the corresponding Lomb--Scargle periodograms.}
\label{fig:appendix_harmonic}
\end{figure}

When $|\eta_{\mathrm{model}}|>1$, the orbital-frequency component has the larger semi-amplitude, so the periodogram generally shows more power near $P_{\mathrm{orb}}$. The light curve does not, however, have to remain strictly single peaked throughout this regime. For the idealized model in Equation~\ref{eq:sim}, additional extrema can appear when
\begin{equation}
|\eta_{\mathrm{model}}|
=
\left|\frac{A_1}{A_2}\right|
<4.
\end{equation}
At $|\eta_{\mathrm{model}}|=4$, the additional stationary points merge with a conjunction extremum and no longer form distinct extrema. As $|\eta_{\mathrm{model}}|$ decreases, the second harmonic becomes more important, the double-peaked structure strengthens, and the relative periodogram power near $P_{\mathrm{orb}}/2$ increases. When $|\eta_{\mathrm{model}}|\sim1$, the features near $P_{\mathrm{orb}}$ and $P_{\mathrm{orb}}/2$ can have comparable strengths, although their exact relative powers also depend on the sampling window and noise realization. For $|\eta_{\mathrm{model}}|\ll1$, the second harmonic dominates, and the periodogram peak near $P_{\mathrm{orb}}/2$ can greatly exceed the peak near $P_{\mathrm{orb}}$. The special case $\eta_{\mathrm{model}}=0$ corresponds to $A_1=0$, leaving only the second-harmonic component. These regimes are illustrated by the simulated light curves and Lomb--Scargle periodograms in Figure~\ref{fig:appendix_harmonic}.

The phase-locked harmonic model provides a quantitative description of the orbital-frequency and second-harmonic contributions to the observed modulation. The sector-to-sector waveform changes discussed in Section~\ref{sec:longterm} are characterized separately using the empirical Fourier model described in Appendix~\ref{app:sector_metrics}.

\section{Harmonic Analysis of Individual \textit{TESS} Sectors}
\label{app:sector_metrics}

This appendix describes the empirical sinusoidal fits used to characterize the long-term changes discussed in Section~\ref{sec:longterm}. For each \textit{TESS} sector, we fitted the median-normalized, unbinned light curve with a linear Fourier model containing sine and cosine terms at the orbital frequency and its second harmonic. This model characterizes the sector-dependent waveform shape through the relative amplitudes and phases of the two harmonic components:
\begin{equation}
f(\phi)=c_0+c_1\cos(2\pi\phi)+s_1\sin(2\pi\phi)+c_2\cos(4\pi\phi)+s_2\sin(4\pi\phi),
\label{eq:sector_harmonic_model}
\end{equation}
where $\phi$ is the orbital phase, $c_0$ is the constant baseline, and $(c_1,s_1)$ and $(c_2,s_2)$ are the coefficients of the orbital-frequency and second-harmonic components. We define their nonnegative semi-amplitudes as
\[
A_{f_{\mathrm{orb}}}=(c_1^2+s_1^2)^{1/2},
\qquad
A_{2f_{\mathrm{orb}}}=(c_2^2+s_2^2)^{1/2},
\]
and the relative harmonic strength as
\[
\mathcal{R}=\frac{A_{2f_{\mathrm{orb}}}}{A_{f_{\mathrm{orb}}}},
\qquad
A_{f_{\mathrm{orb}}}>0.
\]
These amplitudes describe the sector-resolved harmonic content but do not preserve the sign of the conjunction asymmetry. They are therefore distinct from the signed, phase-locked coefficient $A_1$ and the ratio $\eta_{\mathrm{model}}$ defined in Appendix~\ref{app:harmonic_model}.

The peak-to-trough amplitude and the phases of the global maximum and minimum were measured from the full fitted model over one orbital cycle. For double-peaked profiles, $\phi_{\max}$ and $\phi_{\min}$ refer only to the brighter of the two maxima and the deeper of the two minima. We calculated the residual root-mean-square (RMS) scatter from the unbinned data after subtracting the fitted model. Both the modulation amplitudes and residual RMS values are reported as percentages of the median flux in each sector.

\begin{table*}[!htbp]
\centering
\footnotesize
\setlength{\tabcolsep}{2.5pt}
\renewcommand{\arraystretch}{1.08}

\begin{threeparttable}

\caption{Orbital Harmonic Properties for Individual \textit{TESS} Sectors.}
\label{tab:sector_harmonic_metrics}

\begin{tabular}{lcccccccc}
\hline\hline
\multicolumn{1}{c}{Source}
& Sector
& $A_{f_{\mathrm{orb}}}$
& $A_{2f_{\mathrm{orb}}}$
& $\mathcal{R}$
& P2P
& $\phi_{\max}$
& $\phi_{\min}$
& Residual RMS \\
\multicolumn{1}{c}{(PSR)}
& 
& (\%)
& (\%)
& 
& (\%)
& 
& 
& (\%) \\
\hline

J1023$+$0038
& 8   & 10.53 & 1.81 & 0.17 & 21.07 & 0.994 & 0.504 & 18.74 \\
& 35  & 11.73 & 1.45 & 0.12 & 23.48 & 0.983 & 0.500 & 13.45 \\
& 45  & 7.42  & 1.96 & 0.26 & 15.14 & 0.090 & 0.500 & 16.12 \\
& 46  & 8.55  & 1.65 & 0.19 & 17.61 & 0.926 & 0.508 & 18.66 \\
& 62  & 10.30 & 1.48 & 0.14 & 20.63 & 0.996 & 0.520 & 18.29 \\
& 72  & 10.38 & 0.62 & 0.06 & 20.78 & 0.021 & 0.512 & 15.27 \\
& 89  & 6.85  & 1.44 & 0.21 & 13.80 & 0.982 & 0.535 & 19.57 \\
\hline

J1227$-$4853
& 64  & 35.36 & 5.45 & 0.15 & 71.63 & 0.951 & 0.507 & 44.40 \\
& 99  & 36.84 & 5.25 & 0.14 & 74.11 & 0.045 & 0.505 & 51.81 \\
& 101 & 45.18 & 3.85 & 0.09 & 90.37 & 0.007 & 0.513 & 42.20 \\
\hline

J1417$-$4402
& 38  & 1.42 & 14.82 & 10.46 & 31.52 & 0.740 & 0.995 & 6.07 \\
& 65  & 1.17 & 15.09 & 12.93 & 31.80 & 0.737 & 0.991 & 6.26 \\
& 102 & 2.93 & 13.40 & 4.57  & 30.96 & 0.231 & 0.493 & 5.38 \\
\hline

J2039$-$5617
& 67  & 7.04  & 9.84  & 1.40 & 29.54 & 0.786 & 0.501 & 54.02 \\
& 94  & 7.36  & 10.39 & 1.41 & 31.09 & 0.245 & 0.529 & 53.40 \\
& 101 & 12.72 & 12.58 & 0.99 & 44.21 & 0.785 & 0.487 & 82.61 \\
\hline

J2339$-$0533
& 70 & 76.32 & 10.84 & 0.14 & 152.65 & 0.999 & 0.494 & 51.01 \\
& 92 & 66.10 & 9.83  & 0.15 & 132.25 & 0.002 & 0.492 & 76.89 \\
\hline
\end{tabular}

\begin{tablenotes}[flushleft]
\footnotesize
\item \textbf{Notes.}
All source names refer to pulsars (PSRs).
Definitions of the fitted quantities are given in Appendix~\ref{app:sector_metrics}.
\end{tablenotes}

\end{threeparttable}
\end{table*}

For the sector-resolved fits, we iteratively clipped the model residuals using the median absolute deviation to limit the influence of strong flares and instrumental outliers. A $6\sigma$ threshold was used for PSR~J1023$+$0038 so that genuine accretion-driven variability was retained, while a $3\sigma$ threshold was used for the other systems. Some targets have low median \texttt{PDCSAP} fluxes and substantial photometric scatter, so the fractional amplitudes and residual RMS values should be interpreted together with the phase-folded light curves. For faint and strongly contaminated targets, values above 100\% can result from the low median \texttt{PDCSAP} flux and do not necessarily correspond to intrinsic luminosity variations of the same fractional size.

\bibliographystyle{raa}
\bibliography{sample701,psrrefs}

\end{document}